\PassOptionsToPackage{fleqn}{amsmath}

\PassOptionsToClass{
  review=false,
  anonymous=false,
  timestamp=false,
  balance=false,
  nonacm=true,
  screen=true,
  authordraft=false
}{acmart}

\documentclass[acmsmall]{acmart}

\input{datalabmacros}
\graphicspath{{/figs/}}

\renewcommand\footnotetextcopyrightpermission[1]{}
\setcopyright{none}

\usepackage{mathtools}  %

\begin{document}
\title{How declarative is your query language?}

\author{Wolfgang Gatterbauer}
\orcid{0000-0002-9614-0504}
\affiliation{%
  \orcidicon{0000-0002-9614-0504}  
  \institution{Northeastern University}
  \city{Boston}
  \state{Massachusetts}
  \country{USA}
}

\begin{abstract}
Is relational algebra declarative?
A standard database textbook calls it
\emph{conceptually procedural} and
\emph{essentially declarative} in the same paragraph.
What changes from one sentence to the next is the
question.

We define three meanings of declarativity and trace it through the
database literature.
\circledAnswer~\emph{Answer declarativity} concerns whether a
query directly characterizes each candidate answer.
\circledEvaluation~\emph{Evaluation declarativity}  concerns how much
freedom the implementation has in obtaining the result.
\circledAbstraction~The \emph{level of abstraction}  determines how much
detail the query author can leave implicit.

The distinction matters for a recent claim that bag
semantics cannot be declarative.
An optimizer may choose among many plans that produce
exactly the same bag (\circledEvaluation).
But can a query specify \emph{how often} a tuple
qualifies as directly as classical relational calculus
specifies \emph{whether} it qualifies (\circledAnswer)?
We show that it can.
For the logical fragment of Abstract Relational Calculus,
we extend Tarski's recursive definition of satisfaction
to count how often a formula holds under an assignment.
We prove that the count is positive exactly when the
formula holds under the same assignment on the database
with duplicates removed.
Thus, at every step, the answer to \emph{how often}
also tells us \emph{whether}.
\end{abstract}

\maketitle

\section{Declarative in what sense?}
\label{sec:introduction}

In discussions of relational language design, two people
can agree on virtually every detail of how a query language
works and still disagree on whether it is declarative.
Both agree that being declarative is a good thing.
Both know exactly what they mean by ``declarative.''
Neither suspects that the other means something else.

The literature tells a similar story.
In 1966, Landin~\cite[Section~9]{landin1966next}
drew the familiar distinction between specifying
\emph{what} a machine should accomplish and
prescribing \emph{how} it should do so.
His very next sentence is worth remembering.
``\emph{Put that way, the distinction will not stand up to close
investigation.}''
Nearly four decades later, Van Roy and
Haridi~\cite[Section~3.1]{vanroy2004concepts} revisited
the same distinction in a section aptly titled
``What is declarativeness?''
As they observed, ``\emph{This vague intuition covers many
different ideas.}''
Lampson~\cite[p.~79]{lampson2021hints} once chose
``Declarative Programming'' as the title of an essay.
The title seemed safe.
After all, as our two colleagues would agree,
``\emph{everyone knows that declarative is good}.''
Then came the time to write the essay.
``\emph{I realized that I didn't actually know what
declarative programming is, and searching the
literature didn't help much.}''

\begin{figure}[t]
  \centering
  \begin{subfigure}[t]{.3\linewidth}
      \centering
      \vspace{0pt}
      \includegraphics[scale=0.28]{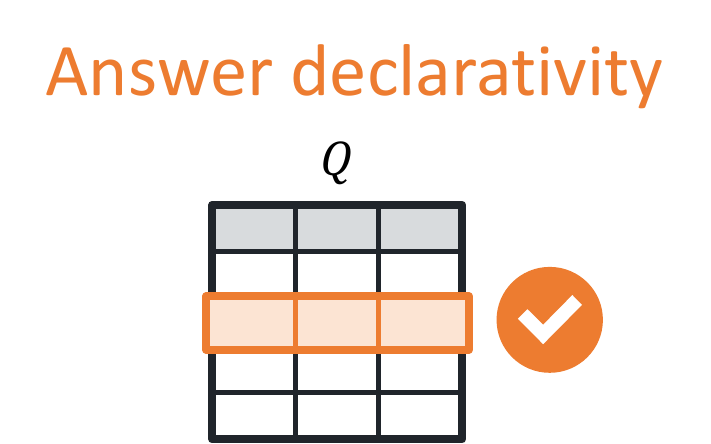}
      \caption{\circledAnswer}
      \label{Fig_answer}
  \end{subfigure}
  \hspace{1mm}
  \begin{subfigure}[t]{.3\linewidth}
      \centering
      \vspace{0pt}
      \includegraphics[scale=0.28]{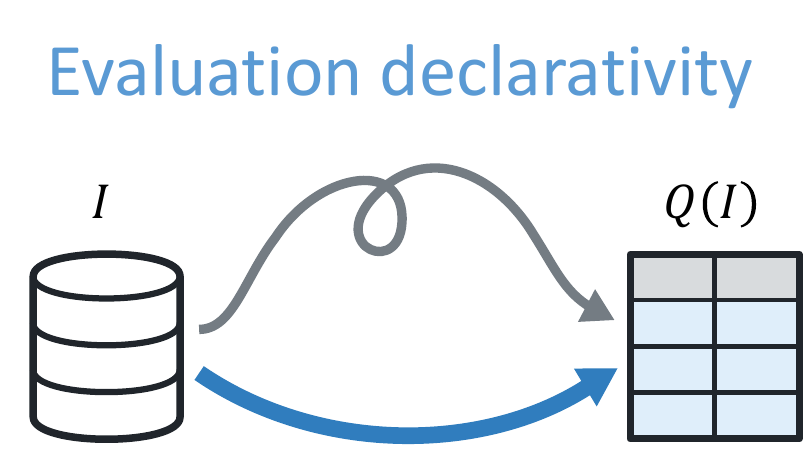}
      \caption{\circledEvaluation}
      \label{Fig_evaluation}
  \end{subfigure}
  \caption{Two questions about the same query.
(a)~\emph{\HL{Answer declarativity}[answer-declarative].}
Does the query directly specify whether a given
candidate answer qualifies and, for bags, how often?
(b)~\emph{\HL{Evaluation declarativity}[evaluation-declarative].}
How much freedom does the implementation have
in obtaining the result?}
  \label{Fig_intro}
\end{figure}

In two tutorials on relational language design
at SIGMOD'26~\cite{gatterbauer2026sigmodTutorial}
and VLDB'26~\cite{gatterbauer2026vldbTutorial},
we set out to give more precise names to concepts
we often take for granted in the database community.
Our aim here is to \emph{disentangle declarativity}.
In \cref{sec:notions of declarativity}, we define and then trace
three meanings of the term through the database
literature.
To understand how our two colleagues could disagree,
we need only distinguish the first two
(\cref{Fig_intro}).

\begin{enumerate}
    \item[\circledAnswer] \textbf{Answer declarativity}:
    A query expression is \emph{\HL{answer-declarative}}
    if it directly specifies, for any candidate answer,
    \emph{whether} it qualifies under set semantics or
    \emph{how often} it qualifies under bag semantics.

    \item[\circledEvaluation] \textbf{Evaluation declarativity}:
    A query expression is \emph{\HL{evaluation-declarative}}
    to the extent that it leaves the implementation
    free to choose how to obtain the result it specifies.
    A \emph{\HL{conceptual evaluation strategy}} can describe
    in considerable detail how one \emph{could} compute
    the result without prescribing how the implementation
    \emph{must} compute it.
\end{enumerate}

A third question concerns the \emph{level of
abstraction}~(\circledAbstraction).
How much detail can the query author leave implicit?
For example, we can specify a join without writing
two nested loops, even if the implementation is
required to execute precisely those loops.

The distinction becomes particularly interesting for bags.
There is little mystery about how a bag query can be
\emph{\HL{evaluation-declarative}}~(\circledEvaluation).
Just consider SQL:
A database system can choose among several execution plans
that produce exactly the same tuples with exactly the same
multiplicities.
The more subtle question concerns
\emph{\HL{answer declarativity}[answer-declarative]}~(\circledAnswer).
Suppose $(a)$ occurs $3$ times in $R(A)$ and
$2$ times in $S(A)$.
Their natural join contains $6$ copies of $(a)$.
An implementation may enumerate the matching pairs
or count the occurrences in each input and multiply.
This is \emph{evaluation freedom}~(\circledEvaluation).
Now fix a \emph{single} candidate answer, $(a)$.
Classical relational calculus tells us directly
\emph{whether} it qualifies.
Can a formula tell us just as directly that it
qualifies \emph{$6$ times}~(\circledAnswer)?

Over sets, the natural join of two relations with
the same schema is also their intersection.
In our example, bag intersection keeps $2$ copies
of $(a)$, whereas the join produces $6$.
Which operation should logical conjunction express?
Libkin~\cite[Theorem~5.1]{libkin2026declarative}
requires conjunction to express bag intersection
when the conjuncts have the same free variables
and bag join when they have different free variables.
He proves that these requirements are incompatible
in his framework.
His abstract draws the broader conclusion that
bag semantics cannot be declarative.

But why should \emph{answer declarativity} require
conjunction to express bag intersection?
In \cref{sec:bag-declarativity}, we interpret
conjunction uniformly as a join.
For the logical fragment of Abstract Relational
Calculus (ARC)~\cite{gatterbauer2026abstract},
we give a \emph{compositional} extension of Tarski's
definition of satisfaction.
Suppose the output tuple variable is the only free
variable of the query body.
Once we fix it to a candidate answer, the number of
times the body is satisfied tells us exactly how
often that answer occurs.
We prove that we recover \emph{Boolean truth} at
every step of the recursion.
Under each assignment, a formula's count is positive
exactly when the formula holds on the database with
duplicates removed~(\cref{thm:truth-from-counts}).
Thus, \emph{bag semantics can be answer-declarative}.

With Landin's warning in mind, we are more confident
in the \emph{distinction between the two meanings} than in the precise boundaries of
either definition.
Consider a query asking for the sum of a column
of integers.
Does saying that a candidate qualifies if it equals
that sum characterize the answer
\emph{directly}~(\circledAnswer)?
Or have we simply restated the query?
Whatever our answer, we can ask a separate question.
May the implementation compute partial sums in
parallel and then add them~(\circledEvaluation)?

Our plea is a modest one.
The next time someone lists declarativity among
the virtues of a query language, let us first ask,
``Declarative in what sense?''
We may still disagree, but at least we will know
what we disagree about.

\section{Three different notions of declarativity}
\label{sec:notions of declarativity}

We begin by disentangling the two notions of
declarativity introduced above, one concerning
the \emph{characterization of answers}~(\circledAnswer),
the other the \emph{choice of evaluation
strategy}~(\circledEvaluation).
We then revisit a third meaning of the term
that figured prominently in the early discussions
of relational languages, namely the
\emph{level of abstraction}~(\circledAbstraction).

\subsection{Answer declarativity (\textnormal{\circledAnswer})}
\label{sec:answer-declarativity}

\begin{definition}[Answer declarativity]
A query expression is \emph{\HA{answer-declarative}} if it
directly specifies, for an arbitrary candidate answer,
\emph{whether} it qualifies under set semantics or
\emph{how often} it qualifies under bag semantics.
\end{definition}

\subsubsection{Direct specification}
By \emph{directly} we mean that the query expression
itself states a condition on the input and the
candidate answer.
Given the complete result of any query, we could
always look up whether a particular answer occurs
and how often.
Allowing this would make the definition vacuous.

Consider two ways of projecting a relation $R(A,B)$
onto $A$ under set semantics,
\[
    \pi_A(R)
    \qquad\text{and}\qquad
    \arcSet{q(A)\mid\exists r\in R[q.A=r.A]}.
\]
Where in each expression can we supply a candidate
answer, say $(a)$?
On the right, we fix $q$ to $(a)$ and ask whether
some tuple in $R$ has $a$ as its $A$ value.
On the left, $A$ names an attribute.
There is no place for the candidate value $a$.

Both expressions specify the same query.
In both cases, $(a)$ qualifies if some tuple in $R$
has $a$ as its $A$ value.
In the first expression, we know this from the
meaning of projection.
In the second, we can read this condition directly
off the query.%
\footnote{We could, of course, write
$\arcSet{q(A)\mid q\in\pi_A(R)}$.
We have now made the candidate answer explicit.
The condition under which it qualifies, however,
is still implicit in the meaning of projection.}

\subsubsection{Membership declarativity}
Our earlier tutorials on relational language
design~\cite{gatterbauer2026sigmodTutorial,gatterbauer2026vldbTutorial}
focused on answer declarativity for sets.
We called this special case \emph{membership declarativity}.

Consider the familiar set builder notation of
Tuple Relational Calculus,
\[
    Q(D)\coloneqq\arcSet{q\mid F(q)}.
\]
For a fixed database $D$, the expression $F(q)$
to the right of the bar is a \emph{Boolean condition}
on the candidate answer.
Given a candidate tuple $t$, we fix $q$ to $t$
and write $F(t)\in\mathbb B$ for the resulting
truth value.
The condition returns true exactly when $t$ belongs
to the result,
\[
    t\in Q(D)
    \quad\Longleftrightarrow\quad
    F(t).
\]

In the relational calculus formulation of our
projection query, fixing $q$ to $(a)$ turns
the membership condition
\[
    \exists r\in R[q.A=r.A]
    \qquad\text{into}\qquad
    \exists r\in R[a=r.A].
\]
We have fixed the candidate answer $q$.
The variable $r$ still ranges over all tuples in $R$.

\subsubsection{From membership to multiplicity}
What changes when we move from sets to bags?
Consider two representations of the same bag,
\[
    \arcBag{(a,c),(a,c),(b,d)}
    \qquad\text{and}\qquad
    \{(a,c)\mapsto 2,\ (b,d)\mapsto 1\},
\]
where tuples omitted on the right have multiplicity zero.

In our tutorials, the first representation led us
to question whether bags admit answer declarativity.
A membership test tells us to include $(a,c)$.
If we apply the test a second time, we get the
same answer.
But what tells us to apply it a second time in
the first place?
The second representation suggests a way out.
We need only ask about the candidate tuple $(a,c)$ once.
We ask \emph{how often} it qualifies.
The answer is $2$.
There is no need to tell the two occurrences apart.

We can now use the very same query body in the
set builder and its generalization to bags,
\[
    \arcSet{q\mid F(q)}
    \qquad\qquad
    \arcBag{q\mid F(q)}.
\]
In the set builder, the condition returns a Boolean
value $F(t)\in\mathbb B$ telling us \emph{whether}
$t$ qualifies.
In the bag builder, it returns a natural number
$F(t)\in\mathbb N$ telling us \emph{how often}.%
\footnote{In \cref{sec:formula-multiplicity}, we make
the dependence on the database $D$ and the assignment
$\eta$ explicit.
When $q$ is the only free variable of $F$, we write
the count $F(t)$ more explicitly as $c_{D,\eta}(F)$,
where $\eta=\{q\mapsto t\}$ is the assignment that
fixes $q$ to the candidate tuple $t$.}
Writing $c_t(T)$ for the multiplicity of $t$ in a
bag $T$, we thus have for the bag query $Q$ on
the right
\[
    c_t(Q(D))=F(t).
\]
For sets, the only possible counts are $0$ and $1$.
Asking \emph{how often} a tuple occurs thus amounts
to asking \emph{whether} it occurs.
Bags simply admit more possible counts.%
\footnote{The choice of $\mathbb N$ still leaves open
how the logical connectives combine counts.
If two comparisons each succeed once, for example,
should their disjunction succeed once or twice?
We return to this question in \cref{sec:collection operators}.}

Specifying the multiplicity of each candidate tuple
completely determines the bag.
Can we actually give the familiar formulas of
relational calculus such a counting interpretation?
In \cref{sec:bag-declarativity}, we do so for the
logical fragment of Abstract Relational Calculus
(ARC)~\cite{gatterbauer2026abstract} by extending
Tarski's recursive definition of satisfaction.

\subsubsection{Relational calculus and generators}
\label{sec:RC}
Return to our projection query,
\begin{equation}
    \arcSet{q(A)\mid\exists r\in R[q.A=r.A]}.
    \label{eq:RC query}
\end{equation}
Consider two ways of reading it.

($i$) In Tuple Relational Calculus, we start with a
candidate \emph{output} tuple $q$ and ask whether
some tuple $r$ in $R$ has the same $A$ value.
The body directly states the membership condition.
Relational calculus is perhaps the clearest example
of membership declarativity.

($ii$) In our original account of
ARC~\cite{gatterbauer2026abstract}, we started
with the \emph{input} tuples and explained how
they contribute to the output.
We read $r\in R$ as a \emph{\HA{generator}}.
A generator supplies successive values for a
variable from a collection.
Each occurrence of a tuple $r$ in $R$ contributes
its $A$ value to the output.
Whether we retain duplicates is a matter of
\emph{semantic convention}~\cite[Section~2.7]{gatterbauer2026abstract}.

Readers familiar with Haskell will recognize the same
idea in a list comprehension~\cite[Section~3.11]{marlow2010haskell}.
For a binary relation $R(A,B)$ represented by a list
\texttt{rs} of pairs, we would write
\begin{verbatim}
    [a | (a,_) <- rs]
\end{verbatim}
The generator \texttt{(a,\_) <- rs} supplies one pair
at a time.
The head \texttt{a} retains its first component.

The two readings become particularly clear when
we consider the role of the equality $q.A=r.A$.
We can read it in either direction.
With $r$ fixed, it tells us which value to contribute.
With $q$ fixed, it tells us which contributions to count.
For example, $(a,1)$ and $(a,2)$ each contribute $(a)$.
Conversely, with $q$ fixed to $(a)$, both are matches.
Under set semantics, we ask whether there is at least
one such match.
Under our bag semantics, we ask how many there are.

In \cref{sec:bag-declarativity}, we show how the
two readings coexist throughout the logical fragment
of ARC, even under bag semantics.

\subsubsection{Answer Set Programming and Second-Order Logic}
What constitutes an individual candidate answer?
So far, we have taken it to be a tuple.
In Answer Set Programming (ASP)
and Second Order Logic (SOL),
it can itself be
an entire relation.

Consider the following \texttt{clingo} program specifying
the proper $3$-colorings of a graph $G=(V,E)$, with
vertices and edges given by the predicates \texttt{v}
and \texttt{e}, respectively.
\begin{verbatim}
1 { color(X,1..3) } 1 :- v(X).
:- e(X,Y), color(X,C), color(Y,C).
#show color/2.
\end{verbatim}
The first rule requires each vertex to receive exactly
one of three colors.
The second prohibits adjacent vertices from receiving
the same color.
The last line specifies which predicate to display.

For a triangle with vertices $a$, $b$, and $c$,
one possible answer is the relation
\[
    C=\arcSet{(a,1),(b,2),(c,3)}.
\]
The triangle admits six proper colorings.
Each coloring is an individual \emph{answer}.
The collection of all six colorings is the \emph{result}
in our notation.

To see the connection to second-order logic, write
$\varphi(G,C)$ for the two conditions on a candidate
relation $C\subseteq V\times\{1,2,3\}$.
Compare
\[
    \exists C\,[\varphi(G,C)]
    \qquad\text{and}\qquad
    \arcSet{C\mid\varphi(G,C)}.
\]
The first asks whether $G$ admits a proper $3$-coloring.
The second asks for all such colorings and thus
returns a set of sets~\cite{gatterbauer2026vldbTutorial}.
To test membership in this set, we fix an entire
coloring $C$ and ask whether it satisfies the two
conditions stated in the program.

Similarly, when asking for all satisfying assignments
of a $3$-SAT instance, an individual candidate answer
is an entire truth assignment.
It qualifies if it satisfies every clause.

\subsubsection{Aggregation}
Can a query containing aggregates be answer-declarative?

Consider a nonempty relation $R$ with a numerical
column $A$ containing no nulls.
We ask for the largest value in that column.%
\footnote{Under these assumptions, the corresponding
SQL query is \texttt{select max(A) as A from R}.}
\[
    \arcSet{q(A)\mid\Gamma^*\,r\in R[q.A=\max(r.A)]}.
\]
Under set semantics, we can express the same query
without aggregation,
\[
    \arcSet{q(A)\mid
        \exists r\in R[
            q.A=r.A\land
            \neg\exists s\in R[s.A>r.A]
        ]}.
\]
A candidate qualifies if it occurs in column $A$
and no larger value occurs in that column.%
\footnote{The equivalence can break down in two
interesting ways.
For an empty input, the existential formulation
returns no tuple, whereas SQL's \texttt{MAX}
returns one tuple containing \texttt{NULL}.
Under bag semantics, a maximum occurring three
times gives rise to three matches in the existential
formulation (\cref{sec:bag-declarativity}), whereas
the aggregate returns the maximum once.
Both the treatment of empty inputs and that of
duplicates are matters of semantic convention in
ARC~\cite[Sections~2.6 and~2.7]{gatterbauer2026abstract}.}

This example raises two separate questions:
($i$) \emph{Is an equivalent formulation sufficient?}
Does the existence of the second expression make
the first one answer-declarative?
We are inclined to say no, for the same reason
as in our projection example.
Otherwise, we could transfer answer declarativity
between languages simply by establishing their
expressive equivalence.

($ii$) \emph{What about the aggregate expression
as written?}
Suppose we replace $\max$ by $\mathrm{sum}$ in
the first expression.
The sum may occur nowhere in the input.
Yet the expression appears to state a perfectly
precise condition on a candidate answer.
It qualifies exactly when it equals the sum of
the values in column $A$.

To see why we might hesitate, consider a histogram.
Suppose we ask how often each $A$ value occurs in $R$
and obtain the following result,
\[
    \arcSet{(a,3),(b,2),(c,2),(d,1)}.
\]
How can we check whether a candidate answer $(a,3)$
qualifies?
We simply count the occurrences of $a$ in column $A$
and check whether there are exactly three.
Notice how the two components of the candidate
answer play different roles.
The first tells us \emph{what to count}, the second
\emph{which count to expect}.
We never need to construct the rest of the histogram.%
\footnote{Notice also the distinction between a count
and a multiplicity.
Although $a$ occurs three times in column $A$,
the histogram contains $(a,3)$ only once.
Here $3$ is part of the answer, whereas $1$ is
its multiplicity.
More generally, we can use aggregation to turn
the multiplicity of a value into an ordinary
attribute of an answer tuple.}

Now consider two queries \emph{about} the histogram:
($i$) \emph{Which} $A$ values occur exactly twice?
Given a candidate answer $b$, we can again simply
count its occurrences in column $A$ and check
whether there are exactly two.

($ii$) \emph{How many} distinct $A$ values occur
exactly twice?
Suppose we propose $2$ as our answer.
Which values should we count?
The question itself tells us to count the values
that occur twice, in this case $b$ and $c$.
If we had proposed $3$ instead, we would still
have counted $b$ and $c$.
Only the final comparison would change.
We seem to have evaluated the entire query from
the inside out.
Much the same happens when we check a proposed
sum by adding up the entire column.

The interesting difference concerns the role
of the candidate answer in the computation.
Even checking whether $(a,3)$ belongs to the
histogram may require examining every tuple in $R$.
Yet \emph{the candidate guides our computation}
from the outset.
In the last example, it appears to enter only
at the very end.%
\footnote{Interestingly, even recursion need not
prevent us from starting with a candidate answer.
Consider, for example, the familiar Datalog query
for reachability in a directed graph,
\(
    P(x,y) \leftarrow E(x,y).
    P(x,y) \leftarrow E(x,z),P(z,y).
\)
Given a candidate answer $(a,c)$, we can ask
whether there is an edge from $a$ to $c$ or
whether there is an edge from $a$ to some $z$
from which we can reach $c$.
The latter gives us another candidate answer,
$(z,c)$, about which we ask exactly the same
question.
More generally, in positive Datalog, a candidate
fact belongs to the least fixed point exactly
when it has a finite proof tree rooted at that
fact~\cite[Section~12.4]{abiteboul1995foundations}.
The proof tree thus allows us to read a recursive
query from the candidate answer back to the
input facts that justify it.}

Is it sufficient for a query expression to state
a condition on a candidate answer?
Or does it also matter \emph{how} the candidate
participates in that condition?%
\footnote{There may be an interesting connection
here to the distinction between free and bound
variables.
Consider again our histogram $H$.
We can express the question of \emph{which} values
occur exactly twice as
\(
    \arcSet{x\mid (x,2)\in H}.
\)
The variable $x$ is free in the membership condition.
Fixing $x=b$ tells us precisely which entry of
the histogram to look for.
Now consider the question of \emph{how many}
values occur exactly twice,
\(
    \arcSet{k\mid
        k=\bigl|\arcSet{x\mid (x,2)\in H}\bigr|}.
\)
The very variable $x$ that previously represented
our candidate answer is now bound by the inner
set builder.
Our new candidate $k$ appears only in the comparison
with the cardinality of the resulting set.
Notice in particular the two occurrences of $2$
when we substitute our candidate answer $k=2$,
\(
    2=\bigl|\arcSet{x\mid (x,2)\in H}\bigr|.
\)
The $2$ on the right is part of the \emph{question}.
The $2$ on the left is a proposed \emph{answer}.
We could propose $3$ instead and would still be
counting precisely the same values.
Indeed, substituting any candidate for $k$ leaves
the entire inner query unchanged.
In both formulations, the candidate answer appears
as a free variable in the condition.
Both thus make the candidate answer \emph{explicit}.
Whether they characterize it equally \emph{directly}
is less clear.}
At what point, if any, does a characterization
of an individual answer cease to be \emph{direct}?
We leave this question open.

\subsubsection{One candidate answer at a time}
For both sets and bags, specifying the contribution
of every candidate answer completely determines
the result.
What distinguishes an answer-declarative expression
is its \emph{unit of specification}.
We characterize the result \emph{one candidate
answer at a time}.%
A more descriptive, if somewhat longer,
name for answer declarativity would be
\emph{direct characterization of individual answers}.
For sets, this amounts to directly specifying
a \emph{membership predicate}.

Recall our histogram example.
To check $(a,3)$, we may have to scan all of $R$,
keeping a single count for $a$.
If we keep a separate count for each $A$ value
we encounter, the very same scan gives us the
entire histogram.
Thus, the work required to check a \emph{single answer}
may thus suffice to compute the \emph{entire result}.

One candidate answer at a time is thus a way of
\emph{specifying} the result.
It is also one possible way of \emph{computing} it.
But how much freedom does an implementation have
to compute it differently?
This brings us to our second notion of declarativity.

\subsection{\textnormal{\circledEvaluation} Evaluation declarativity}
\label{sec:evaluation-declarative}

\begin{definition}[Evaluation declarativity]
A query expression is \emph{\HA{evaluation-declarative}}
to the extent that it leaves the implementation free
to choose how to obtain the result it specifies.
\end{definition}

\subsubsection{Evaluation declarativity is a matter of degree}
Two expressions may specify precisely the same result
and yet leave an implementation different degrees
of \emph{\HA{evaluation freedom}}.
Thus, evaluation-declarativity lives on a spectrum:
At one extreme, the specification prescribes every step
of the computation.
At the other, only the observable result is binding.

More precisely, let $e$ be an expression specifying
a query $Q$, and write $\llbracket e\rrbracket(I)$
for the result it specifies on input $I$.
At the latter extreme, the implementation may choose
any evaluation plan $P$ satisfying
\[
    P(I)=\llbracket e\rrbracket(I)=Q(I)
    \qquad\text{for every admissible input } I.
\]

Between these two extremes lie many possibilities.
For example, we may prescribe the order in which
several relations are joined while leaving the
implementation free to choose which join algorithms
to use, whether to scan a table or use an index,
and which operations to perform in parallel.
Allowing the optimizer to reorder the joins as well
gives it additional \HL{evaluation freedom}.
More generally, for a fixed query, one specification
offers strictly more \HL{evaluation freedom} than
another if it permits every plan the other permits
and at least one more.

Interestingly, this gives us a \emph{partial order}.%
\footnote{Fix a query $Q$ and a common universe of
evaluation plans.
Let $\mathcal{P}(e)$ denote the set of plans permitted
by a specification $e$ of $Q$.
A specification $e_2$ offers at least as much evaluation
freedom as $e_1$ if
$\mathcal{P}(e_1)\subseteq\mathcal{P}(e_2)$.
We compare sets of admissible plans because different
sets of rewrite rules can generate precisely the same
set of plans.}
Suppose one language permits join reordering but
prescribes the join algorithm, whereas another
permits the choice of join algorithm but prescribes
the join order.
Neither offers strictly more evaluation freedom
than the other.
Each leaves the implementation free to make a decision
that the other reserves for the programmer.

\subsubsection{Conceptual evaluation strategies}
\label{sec:conceptual-strategies}
Consider the following instruction for evaluating an
equijoin $R\bowtie_{R.A=S.A}S$.
\begin{quote}
    ``For each tuple $r$ in $R$, examine every tuple
    $s$ in $S$ and return the pair $(r,s)$ whenever
    $r.A=s.A$.''
\end{quote}
Exactly the same instruction admits two readings.

As a \emph{\HA{conceptual evaluation strategy}}, it
explains what constitutes the correct result, much like
the strategy we routinely teach in our database classes
to explain the meaning of SQL
queries~\cite[Section~5.2]{ramakrishnanGehrke2003}.
An implementation may exploit an index on $S.A$ to
retrieve the matching tuples without explicitly testing
every candidate pair.

As a \emph{mandatory evaluation strategy}, it
requires the implementation to perform the specified
pairwise comparisons.
Replacing them with index lookups would violate the
specification, even though the result would be identical.

A description can thus sound entirely procedural and
still serve as an evaluation-declarative specification.
What matters is how much of that description is binding
on the implementation.

\subsubsection{Answer declarativity as a special case}
Answer declarativity comes with a particularly simple
\emph{implicit conceptual evaluation strategy}.
Assuming a finite domain of candidate answers, we can
enumerate them all and determine for each whether
and how often it qualifies.

Consider again our projection query 
\cref{eq:RC query}
from
\cref{sec:RC}:
\[
    \arcSet{q(A)\mid\exists r\in R[q.A=r.A]}
\]
We could go through every value $a$ in the domain
and ask whether some tuple in $R$ has $a$ as its
$A$ value.
Of course, we would hardly want to examine a million
candidate answers if $R$ contains only ten tuples.
We could simply go through those ten tuples and collect
their distinct $A$ values.

Notice that we have just recovered the generator-based
evaluation strategy of ARC.
We started with a condition on individual \emph{output}
tuples and arrived at an evaluation strategy that
enumerates \emph{input} tuples instead.
The direction in which we specify a query need not
be the direction in which we evaluate it.

Indeed, a purely answer-declarative specification lies
at the most evaluation-declarative end of the spectrum.
It determines the complete result without prescribing
a single step of the computation.
Even the exhaustive enumeration strategy that we could
read directly off the specification is entirely optional.

\subsubsection{Relational algebra}
\label{sec:relational-algebra}
Consider the following relational algebra expression
over two relations $R(A,B)$ and $S(C,D)$,
\begin{equation}
    \pi_{-B,D}\bigl(R\bowtie_{A<C}S\bigr).
    \label{eq:query RA comparison}
\end{equation}
Read from the inside out, the expression tells us to
first join the two relations and then project away
the attributes $B$ and $D$.%
\footnote{The \emph{project-away operator} $\pi_{-B,D}$
specifies which attributes to discard.
The more familiar \emph{projection operator} $\pi_{A,C}$
specifies which attributes to retain.
For our two schemas, the two expressions are equivalent,
yet each makes something different immediately apparent.
The former tells us which attributes we can discard
before the join.
The latter tells us the schema of the result without
requiring us to know the complete schemas of the inputs.
Indeed, adding attributes $E$ and $F$ to $R$ would
leave the output schema of $\pi_{A,C}$ unchanged,
whereas $\pi_{-B,D}$ would retain both new attributes.
More generally, writing $\operatorname{attr}(F)$ for
the set of attributes of a relational expression $F$,
we have
$\pi_{-X}(F)=\pi_{\operatorname{attr}(F)\setminus X}(F)$.}
Since neither $B$ nor $D$ participates in the join
condition, we could equally well discard them
\emph{before} performing the join,
\[
    \pi_{-B}(R)\bowtie_{A<C}\pi_{-D}(S).
\]
The rewrite preserves the result.
But is an optimizer allowed to perform this rewrite?

That depends on how we read the original expression.
Suppose it represents the logical query plan that a
database system derives from an SQL query.
The optimizer is free to replace it with an equivalent
expression, such as the one above.
Now suppose we give the very same expression to an
execution engine with instructions to perform the
operations in the order specified.
Pushing the projections below the join would now
violate those instructions, even though it would
preserve the result.%
\footnote{A related distinction is familiar from
the separation between \emph{logical} and
\emph{physical} query plans.
For example, PostgreSQL's \texttt{EXPLAIN} command
displays the execution plan chosen by the optimizer,
including such decisions as which access paths
and join algorithms to use.}

In both readings, the expression describes a way
of obtaining the result.
In both, the join comes first.
Only in the second is the implementation
\emph{required} to join first.
We can thus specify \emph{what} we want by
describing \emph{how} one could obtain it,
without committing to that particular computation
(thus, without \emph{prescribing} this computation).
We cannot tell how evaluation-declarative an
expression is simply by looking at it.
To determine how much \HL{evaluation freedom}
the implementation has, we also need to know
which parts of the description are binding.

\subsubsection{The role of the optimizer}
\label{sec:role of optimizer}
There is a further distinction between what an
optimizer is \emph{allowed} to optimize and what
it is \emph{able} to optimize.
Even when both the syntax and the semantics of
a language remain unchanged, successive generations
of optimizers may exploit ever more of the
\HL{evaluation freedom} that the language permits.

Consider again Haskell.
In a 2024 lecture on list comprehensions,
Hutton~\cite[31:51]{hutton2024list} offers his
students a particularly memorable piece of advice.
``You write clear, concise, correct programs,
and you let the compiler worry about making
them efficient.''
His example is to count the occurrences of the
letter \texttt{s} in \texttt{Mississippi}.
\begin{verbatim}
    length [x | x <- "Mississippi", x == 's']
\end{verbatim}
The expression describes the construction of a list
of the four matching characters and the computation
of its length.
One version of a compiler might generate code that
constructs this intermediate list.
A later version with more powerful optimizations
might combine both operations into a single traversal
without ever constructing it.
This optimization is known as
\emph{fusion}~\cite{coutts2007stream}.
In Haskell, as in ARC, the presence of an explicit
\HL{generator} is perfectly compatible with
\HL{evaluation declarativity}[evaluation-declarative].

The idea behind Hutton's advice predates Haskell
itself.
In his 1984 dissertation,
Wadler~\cite[Abstract]{wadler1984listlessness}
identified intermediate data structures as a
``source of clarity and inefficiency.''
The challenge was to retain the clarity and
eliminate the inefficiency.%
\footnote{In 1993, Gill, Launchbury, and Peyton
Jones~\cite[Section~1]{gill1993shortcut} put it
rather succinctly.
``We want to eat our cake and have it too.''
They wanted to write the clearer of two programs
and have the compiler automatically derive the
more efficient one.
Fittingly, their discussion of list comprehensions
in Section~4 begins with a relational join.}
In 2001, Peyton Jones, Tolmach, and
Hoare~\cite[Section~3.3]{peytonJones2001playing}
anticipated how fusion might influence programming
style.
``We also hope that programmers may adopt a more
modular programming style if they expect fusion
to take place.''
Later, Coutts, Leshchinskiy, and
Stewart~\cite[Section~1]{coutts2007stream}
explicitly connected advances in fusion to the
ability to write programs in an ``elegant
declarative style.''
``We can finally write the code we want to be
able to write without sacrificing performance!''

This leads to a perhaps surprising observation.
A better compiler can make a language
\emph{more declarative in practice} without changing
a single rule of its syntax or semantics.
The evaluation freedom was there all along.
What changes is how much of the optimization
we can confidently leave to the compiler.
The more we can leave to it, the more we can
concentrate on expressing our intent.

\subsubsection{Evaluation freedom within a language}
It is often more informative to discuss the
\HL{evaluation declarativity}[evaluation-declarative]
of individual language constructs than that of
an entire language.
In \cref{sec:role of optimizer}, we held the
expression fixed and varied the optimizer.
Even when we hold both the language and the
optimizer fixed, the opportunities for optimization
can differ considerably from one expression to
another for two distinct reasons.

\begin{enumerate}
    \item \emph{Different queries admit different
    rewrites.}
    A conjunctive query involving many relations
    may admit a large number of equivalent join
    orders.
    With nested aggregates, we can sometimes even
    collapse two levels of aggregation into one.
    Suppose we compute the highest salary in each
    department and then take the highest of these
    salaries.
    We could equally well compute the highest salary
    in the entire company and dispense with the
    grouping altogether.
    Now replace the inner \texttt{MAX} with
    \texttt{AVG}.
    The earlier rewrite eliminating the grouping
    is no longer valid.
    Indeed, reassigning employees to departments
    can change the highest departmental average
    without changing a single salary.

    \item \emph{Even for the same task, different
    language constructs can admit different rewrites.}
    Consider two ways of expressing the same
    matrix multiplication in Python using NumPy.
    Writing \texttt{A.dot(B).dot(C)} specifies
    the parenthesization $(AB)C$.
    By the time NumPy learns that we also want
    to multiply by $C$, it has already computed $AB$.
    Writing \texttt{np.linalg.multi\_dot([A,B,C])}
    gives NumPy all three matrices at once and
    leaves it free to choose between $(AB)C$
    and $A(BC)$.%
    \footnote{Assume exact arithmetic.
    For matrices of dimensions $1000\times 2$,
    $2\times 1000$, and $1000\times 2$, respectively,
    the first parenthesization produces an
    intermediate matrix with a million entries.
    The second produces one with four.
    Readers familiar with relational databases
    will recognize a close relative of the
    join ordering problem.}
\end{enumerate}

When comparing languages in terms of their
\HL{evaluation declarativity}[evaluation-declarative],
it therefore matters which queries we consider
and which constructs we use to express them.
The NumPy example is particularly revealing.
We have held the task, the language, and even
the library fixed.
Yet 
one construct leaves the implementation more
\HL{evaluation freedom} than the other.

 \subsubsection{Alternative names}
In our earlier SIGMOD tutorial~\cite{gatterbauer2026sigmodTutorial},
we distinguished \emph{membership specification}
from \emph{result specification}.
We now prefer \emph{evaluation declarativity}
over \emph{result declarativity} because it draws
attention to what the specification leaves open,
namely how to obtain the result.%
\footnote{From the perspective of the query author,
we might equally well speak of \emph{plan independence}
or an \emph{execution-independent specification}.
From the perspective of the implementation, we
have called this property \HL{evaluation freedom}
or, more specifically in the context of query
optimization, \emph{optimizer freedom}.
In the terminology of query rewriting, we might
simply ask \emph{which rewrites are allowed}.}

\subsection{\textnormal{\circledAbstraction} Declarativity as a higher level of abstraction}
\label{sec:abstraction}

How did joining two relations become a single step?
In \cref{sec:conceptual-strategies}, we explained
the meaning of a join by two nested loops.
A few paragraphs later, in \cref{sec:relational-algebra},
we described a query in relational algebra as
consisting of just two steps.
First join the two relations, then project away
two attributes.
What happened to the two loops?

Having a join operator at our disposal allows us
to express an operation on two entire relations
without having to specify how to iterate over
their tuples.
We have raised the
level of abstraction.

\begin{definition}[Declarativity as raising the \emph{\HA{level of abstraction}[abstraction]}]
In this third sense, one formulation of a query
is \emph{more declarative} than another to the
extent that it allows us to leave more of the
details of the computation implicit.
\end{definition}

\subsubsection{What counts as a single step?}
\label{sec:a single step}
A remarkably similar observation appears in
Backus's 1977 Turing Award
lecture~\cite[Section~5]{backus1978programming}.
Consider the inner product of two vectors.
One way to compute it is to initialize a running
sum, iterate over the positions of the two vectors,
and add the product of each pair of corresponding
entries to the sum.

Backus gives a functional program consisting of
just three steps.
Pair up the corresponding entries of the two vectors,
multiply the entries of each pair, and add up
the products.
Of course, both programs can be written in a
fixed number of lines, regardless of the length
of the vectors.
The difference lies in what counts as a single
operation.
In the first program, we specify how to add
one product to a running sum and explicitly
repeat this operation for every pair of entries.
In the second, summing an entire vector of
products is itself a single operation.
As Backus puts it, the functional program
``\emph{operates on whole conceptual units}''%
~\cite[p.~617]{backus1978programming}.

Backus explicitly credits Iverson's array language
APL with showing a way beyond what he calls
``\emph{word-at-a-time programming}''%
~\cite[Section~8]{backus1978programming}.
Fittingly, two years later, in his own Turing Award
lecture, Iverson~\cite[Section~1.3]{iverson1980notation}
illustrates the very same inner product under the
heading ``\emph{Subordination of Detail}.''
Given a vector $P$ of prices and a vector $Q$ of
quantities, the single APL expression
$P\mathbin{+.\;\!\times}Q$ 
gives the total cost
of an order.

Another two years later, we encounter the database
counterpart of this idea in yet another Turing
Award lecture.
Looking back at the original motivation for the
relational model, Codd~\cite[Section~2]{codd1982relational}
identifies as one of its three principal objectives
the support of \emph{set-oriented processing},
which he describes as
\begin{quote}
    the ability to express in a single statement
    the processing of multiple sets of records
    at a time.
\end{quote}

The move from operating on individual numbers
to operating on entire vectors thus has a familiar
counterpart in databases.
We move from operating on individual records
(\emph{record-at-a-time}) to operating on
entire relations (\emph{set-at-a-time}).

The analogy goes a little further.
Recall Iverson's example.
How do we know which price goes with which quantity?
In the two vectors, we match entries by
\emph{position}.
Suppose instead that we store prices and quantities
in two relations, each with one tuple per product.
We now match tuples by \emph{product number}.
Interestingly, the first of Backus's three steps,
pairing up corresponding entries, has brought us
back to the very operation with which we began
this subsection.
It is a join.

\subsubsection{Where does relational algebra fit?}
\begin{figure}[t]
  \centering
  \fbox{%
    \includegraphics[scale=0.50]{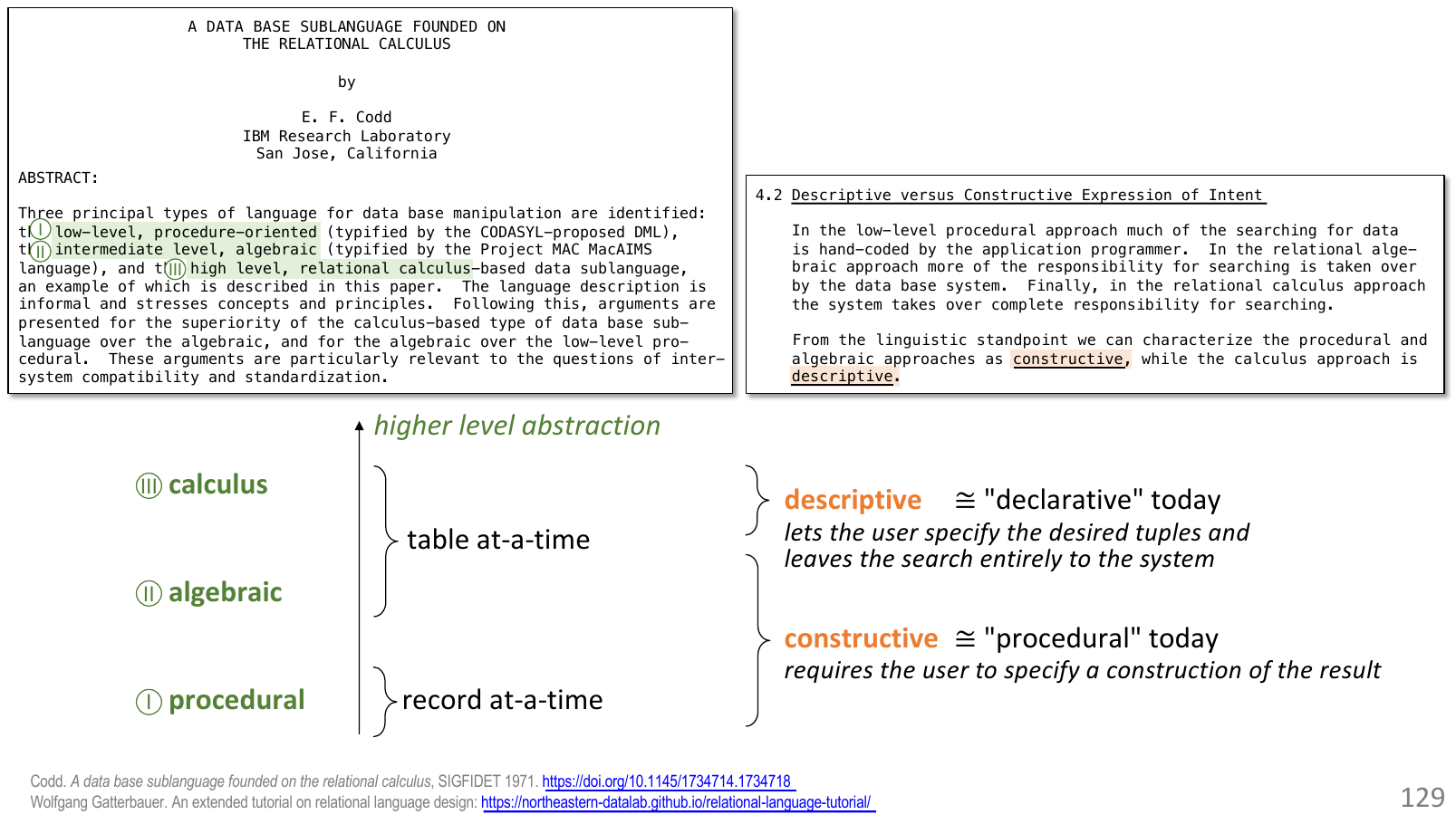}%
  }
  \caption{Two ways of grouping Codd's three levels
    of data sublanguages~\cite{codd1971database}.
    Depending on the distinction we draw,
    relational algebra belongs with either of
    its two neighbors.
    Like relational calculus, it allows us to
    operate on entire relations 
    and thus at a higher \HL{level of abstraction}[abstraction] (left).
    Like low-level procedural languages, it
    describes how to construct the result (right).
    Reproduced from our VLDB 2026
    tutorial~\cite{gatterbauer2026vldbTutorial}.}
  \label{Fig_Codd_Excerpts}
\end{figure}

It is instructive in this regard to revisit Codd's
original classification of data sublanguages.
In his 1971 paper introducing ALPHA,
Codd~\cite[Abstract]{codd1971database} distinguished
three levels (\cref{Fig_Codd_Excerpts}).
\begin{quote}
    Three principal types of language for data base
    manipulation are identified: the low-level,
    procedure-oriented [\ldots], the intermediate
    level, algebraic [\ldots], and the high level,
    relational calculus-based data sublanguage
    [\ldots].
\end{quote}
Notice the position of relational algebra.
Codd placed it \emph{between} the low-level
procedural languages and the relational calculus.
What makes this intermediate position particularly
interesting is that, depending on the property
we have in mind, we can group relational algebra
with either of its two neighbors.

Consider first the braces on the left in
\cref{Fig_Codd_Excerpts}.
Compared with the record-at-a-time access of
earlier database languages, both relational algebra
and relational calculus represented a considerable
increase in the \HL{level of abstraction}[abstraction].
Indeed, in the 1974 debate between proponents of
the relational and network approaches,
Codd and Date~\cite[Section~4, pp.~21--23]{codd1974interactive}
explicitly listed both ALPHA and relational algebra
as meeting their criterion for supporting
nonprogrammers.
Among other things, users should be able to express
relationally complete queries without having to
specify branches, write loops, or manipulate cursors.%
\footnote{Codd and Date illustrate the difference
with a scheduling problem.
Given a machine and a time interval, find a person
who is qualified to operate the machine and
available during that interval.
By rewriting an application originally programmed
in COBOL-DBTG in ALPHA, they eliminate all $15$
\texttt{GO TO} statements, the one
\texttt{PERFORM UNTIL} statement, and all $10$
currency indicators~\cite[pp.~23, 35]{codd1974interactive}.
Interestingly, they explicitly caution that the
length of a program need not decrease at all.
What matters for their argument is which programming
concepts the user can dispense with.}

Now consider the braces on the right.
Already in his 1971 paper, Codd had drawn a second
distinction, under the heading ``Descriptive versus
Constructive Expression of
Intent''~\cite[Section~4.2]{codd1971database}.
\begin{quote}
    From the linguistic standpoint we can characterize
    the procedural and algebraic approaches as
    constructive, while the calculus approach is
    descriptive.
\end{quote}
Under this distinction, relational algebra finds
itself in the company of the low-level procedural
languages.
Both describe how to construct the result,
albeit at very different levels of abstraction.

\subsubsection{From ``constructive'' to ``procedural''}
Eleven years later, we find in
Vardi~\cite[p.~138]{vardi1982complexity} a
classification that has since become familiar
to generations of database students.
\begin{quote}
    There are two major types of relational query
    languages.
    Logical languages, e.g., relational calculus,
    consist of formulas that when applied to a
    database return as an answer the set of all
    tuples that satisfy them.
    These languages are non-procedural in nature.
    Algebraic languages, e.g., relational algebra,
    consist of programs whose basic operations are
    algebraic ones like join and projection.
    These languages are procedural in nature.
\end{quote}

What Codd had called \emph{constructive}, Vardi
here calls \emph{procedural}.
Interestingly, the low-level languages to which
Codd had originally applied the term ``procedural''
no longer enter the comparison.
The distinction is now drawn entirely within the
family of relational query languages.

Notice also how Vardi characterizes the logical
languages.
The answer consists of all tuples that satisfy
a given formula.
We recognize here precisely the intuition behind
\HL{answer declarativity}[answer-declarative]~(\circledAnswer).

There is something particularly instructive about
the role of the join in these two comparisons.
By treating the join as a single operation,
we raise the \HL{level of abstraction}[abstraction]~(\circledAbstraction).
The two nested loops disappear from the query.
Yet the join itself now appears explicitly as
one step in the construction of the result.

\subsubsection{What do we leave to the system?}

Return to our join followed by a projection
from \cref{eq:query RA comparison}.
Suppose the specification requires every join
to be evaluated by nested loops and every operation
to be performed in the order specified.
The programmer still enjoys the convenience of
expressing the join 
as a single operation on
entire relations,
and thus
at a higher \HL{level of abstraction}[abstraction]~(\circledAbstraction).

Now suppose we allow the implementation to choose
the join algorithm and to push the projections
below the join.
We have increased its \HL{evaluation freedom}~(\circledEvaluation)
without changing the level of abstraction at
which the programmer expresses the query.

All three notions of declarativity reflect a
desire to separate concerns.
The last two are particularly easy to conflate.
The programmer may leave implicit what the
implementation is required to do.
Conversely, the programmer may explicitly describe
what the implementation is free to do differently.
We thus have three distinct questions in mind
when asking whether a language is declarative.
Does a query directly characterize its
individual answers~(\circledAnswer)?
How much freedom does the implementation have
in obtaining the result~(\circledEvaluation)?
And how much detail can the programmer leave
implicit~(\circledAbstraction)?
As we will see, all three questions have a long
history in the database literature.

\subsection{Three meanings of declarativity in the literature}

Is relational algebra procedural or declarative?
How far do we have to look in the database literature
to find both answers?
As it turns out, we need not even turn the page.
In one standard textbook, we need only finish
the paragraph.

To see why, let us revisit a few familiar passages
from the database literature through the lens of
our three definitions.
We use color to trace three ideas that have long
gone by the same name.
We highlight passages suggesting
\litAnswer{answer declarativity} \circledAnswer,
\litEvaluation{evaluation declarativity} \circledEvaluation, and
\litAbstraction{abstraction}~\circledAbstraction.
We underline formulations of the familiar distinction
between \emph{what} and \emph{how} that leave room
for more than one reading.
All highlighting reflects our interpretation.

\litSource{Abiteboul, Hull, and Vianu (1995)}
{p.~35}{abiteboul1995foundations}
begin the paragraph in question by drawing a
familiar distinction.
\begin{quote}
    The relational algebra is conceptually a `procedural'
    language because queries are specified by a sequence
    of operations that constructs the answer.
    The relational calculus and datalog are conceptually
    `declarative' because the \litAnswer{tuples in the
    answer are specified by properties they satisfy} \circledAnswer,
    with no reference to an algorithm for producing them.
\end{quote}
In their very next sentence, the authors observe that
an optimizer may transform queries in any of the three
languages almost beyond recognition.
They conclude that
\begin{quote}
    [\ldots] \litEvaluation{in this sense all three
    are essentially declarative} \circledEvaluation.
\end{quote}
The key words are \emph{in this sense}.
The authors first consider how a query characterizes
its answers.
They then consider how much freedom the implementation
has in obtaining them.
In the first sense, they consider relational algebra
procedural.
In the second, they consider it declarative.

Six pages earlier, the same authors had already
combined two of our three notions in a single
definition~\cite[p.~29]{abiteboul1995foundations}.
\begin{quote}
    By declarative, we mean that a query/program is
    specified \litAbstraction{in a high-level manner}~\circledAbstraction
    and that an efficient execution of the program
    \litEvaluation{does not have to follow exactly
    its specification} \circledEvaluation.
\end{quote}
Notice the word \emph{and}.
How much detail the programmer has to provide
and how much of that detail the implementation
has to respect are two different questions.

\litSource{Welty and Stemple (1981)}
{p.~628}{welty1981human}
give the familiar characterization of nonprocedural
languages.
\begin{quote}
    Generally, a language is procedural if it specifies
    a step-by-step method for achieving a result.
    Nonprocedural languages \ul{describe the desired result
    without specifying how it is to be achieved}.
\end{quote}
It is easy to read two different claims into the
underlined passage.
One is that the query tells us directly whether
a candidate answer qualifies.
The other is that the implementation is free to
choose how to obtain the result.

A later paragraph makes the first
reading particularly clear~\cite[p.~628]{welty1981human}.

\begin{quote}
    A relational calculus query describes
    \litAnswer{the elements of the desired relation} \circledAnswer.
    The query is purely descriptive, containing no
    method for achieving the desired relation.
    This type of query is nonprocedural.
\end{quote}
Notice the subtle difference between describing
the desired relation and describing its \emph{elements}.
The latter captures precisely the intuition behind
answer declarativity.

\litSource{Ramakrishnan and Gehrke (2003)}
{pp.~100--101}{ramakrishnanGehrke2003}
draw a similar distinction between relational algebra
and relational calculus.
\begin{quote}
    Queries in relational algebra are composed using
    a collection of operators, and each query describes
    a step-by-step procedure for computing the desired
    answer [\ldots].

    [\ldots] relational calculus, in which a query
    describes the desired answer \ul{without specifying
    how the answer is to be computed} [\ldots].
\end{quote}
Here it is worth asking a question about the
algebraic formulation.
A step-by-step description tells us how we
\emph{could} compute the answer.
Does it also tell us how we \emph{must} compute it?

\litSource{Ullman (1988)}
{p.~21}{ullman1988principles}
starts from the same familiar distinction, with
two particularly interesting additions.
\begin{quote}
    A declarative language is a language in which
    one can express what one wants, \ul{without explaining
    \textbf{exactly} how the desired result is to be
    computed}.
    A language that is not declarative is procedural.
    `Declarative' and `procedural' are \textbf{relative terms},
    [\ldots] with the term `declarative' used for
    languages that require
    \litAbstraction{less specificity regarding the
    required sequence of steps}~\circledAbstraction [\ldots].
\end{quote}
The word \emph{exactly} leaves room for a programmer
to explain, at least in part, how to obtain the result.
How much of this explanation is binding on the
implementation remains open.
By calling `declarative' and `procedural' relative
terms, Ullman also makes explicit that declarativity
admits degrees.

\litSource{Elmasri and Navathe (2015)}
{p.~40}{elmasriNavathe2015}
illustrate what Ullman's ``less specificity''
might look like.
\begin{quote}
    Low-level DMLs are also called
    record-at-a-time DMLs [\ldots].
    High-level DMLs, such as SQL, can specify and
    retrieve \litAbstraction{many records in a single
    DML statement}~\circledAbstraction [\ldots].
    A query in a high-level DML often specifies
    \ul{which data to retrieve rather than how to
    retrieve it} [\ldots].
\end{quote}
Here we can see quite precisely what a higher
level of abstraction buys us.
By expressing an operation on an entire collection,
the programmer can leave the iteration over
individual records implicit.%
\footnote{Recall the comparison with array languages
in \cref{sec:a single step}.
Just as \texttt{SUM(A)} in SQL sums the values
of a column, \texttt{+/A} in APL sums the elements
of a vector, without the programmer having to
write a loop.}

\litSource{Date (2004)}
{pp.~69--70}{date2004introduction}
brings these last two observations together.
Like Ullman, he considers procedurality a matter
of degree.
Like Elmasri and Navathe, he draws attention to
set-level operations.
He then goes one step further and suggests
reconsidering the terminology itself.
\begin{quote}
    [\ldots] the relational operators [\ldots]
    are all \litAbstraction{set-level}~\circledAbstraction.
    As a consequence, relational languages are often
    said to be nonprocedural, on the grounds that
    users specify what, not how---that is, they say
    \ul{what they want, without specifying a procedure
    for getting it}.

    [\ldots] procedurality and nonprocedurality are
    \textbf{not absolutes}.
    [\ldots]
    Perhaps a better way of putting matters would
    be to say that relational languages are at
    \litAbstraction{a higher level of abstraction}~\circledAbstraction
    than nonrelational languages [\ldots].

    Fundamentally, it is this
    \litAbstraction{raising of the level of abstraction}~\circledAbstraction
    that is responsible for the increased productivity
    that relational systems can provide.
\end{quote}

\litSource{Olston et al.\ (2008)}
{Section~1}{olston2008pig}
bring us back to the question of what a step-by-step
description (a conceptual evaluation strategy) requires us to do.
In introducing Pig Latin, they position their
language somewhere between SQL and MapReduce.
\begin{quote}
    We have developed a new language called Pig Latin
    that combines the best of both worlds:
    \litAbstraction{high-level} declarative querying
    in the spirit of SQL, and low-level, procedural
    programming \`a la map-reduce.
\end{quote}
A little later, they explicitly address the question
of whether the order in which we write the steps
determines the order in which they must be
executed~\cite[Section~2.1]{olston2008pig}.
\begin{quote}
    Note that although Pig Latin programs are written
    in a step-by-step fashion,
    \litEvaluation{it is not necessary that the operations
    be executed in that same order} \circledEvaluation.
\end{quote}
Recall that specifying a sequence of operations
was precisely what led Abiteboul et al.\ to call
relational algebra conceptually procedural.
Pig Latin makes this sequence explicit as well.
Yet the freedom to depart from that sequence is
precisely what makes Pig Latin
\emph{evaluation-declarative}.

\litSource{Lampson (2021)}
{p.~79}{lampson2021hints}
gives us one last reason to read on.
In the introduction, we left him wondering what
declarative programming actually meant.
His very next sentence begins
\begin{quote}
    I finally concluded that a program is declarative
    if it has \litAbstraction{few steps}~\circledAbstraction [\ldots].
\end{quote}
Lampson's example is particularly familiar to
database researchers.
Computing the transitive closure of a relation
may require many steps.
Yet in a language that provides transitive closure
as a primitive, the programmer can express the
same computation in a single step.

Whose steps are we counting?
In the very paragraph in which he proposes his
characterization of declarativity, Lampson also
observes that a declarative program is often
easier to optimize because
\begin{quote}
    [\ldots] \litEvaluation{it doesn't commit to
    the sequence of steps the machine should take} \circledEvaluation.
\end{quote}
Notice the two uses of the word \emph{steps}.
The first concerns how many steps the programmer
has to specify.
The second concerns how much freedom the machine
has in choosing which steps to take.

A few sentences later, Lampson introduces yet
another style of declarative programming.
\begin{quote}
    Another declarative style is to write the code
    as a constrained optimization problem [\ldots],
    or as \litAnswer{the solution to an equation:
    $x\mid p(x)$} \circledAnswer.
\end{quote}
Notice how familiar even the notation is.
The variable $x$ represents a candidate answer,
and the predicate $p(x)$ tells us whether it
qualifies.
Lampson's example is the median of a multiset
of numbers, which he characterizes by a condition
on a candidate median.%
\footnote{Interestingly, this example brings us
back to our earlier discussion of aggregation.
How can we tell whether a candidate $x$ is the
median of a nonempty multiset $S$ of even
cardinality?
In our notation, Lampson asks whether there exist
two multisets $L$ and $H$ such that
$L\uplus H = S$,
$|L| = |H|$,
$\max(L) \leq \min(H)$,
$x = \frac{\max(L)+\min(H)}{2}$.
The first three conditions partition $S$ into
a lower and an upper half.
The last condition asks whether $x$ is the
average of the two middle values.
Notice that we could propose an entirely
different candidate median without changing
any of the first three conditions.
Does this \emph{directly} characterize
the candidate answer?}

At the beginning of this subsection, we needed
only to finish a paragraph to find two meanings
of declarativity.
Here, in three consecutive paragraphs, we have
encountered all three.

\medskip

What strikes us in reading these passages together
is how familiar all three notions already are.
Recall the two people with whom we began this article.
Suppose one does not call relational algebra declarative
because a query specifies a sequence of operations
for constructing the result.
The other calls it declarative because the implementation
is free to depart from that very sequence.
Each might readily agree with the other's observation.
Indeed, both might agree that relational algebra is
\emph{evaluation-declarative}~(\circledEvaluation),
yet not \emph{answer-declarative}~(\circledAnswer).
They might even agree that expressing a join as a
single operation on two entire relations represents
a considerable increase in the
\emph{level of abstraction}~(\circledAbstraction).

One purpose of a more precise vocabulary is to help
us resolve disagreements.
Another, perhaps equally important, is to help us
recognize when there was no disagreement to resolve.

\section{Can bag semantics be answer-declarative?}
\label{sec:bag-declarativity}

A membership predicate completely characterizes a set.
For any candidate tuple, it tells us whether the tuple occurs.
For a bag, we also need to know \emph{how often} it occurs.
Can we characterize the \HL{multiplicity} of each candidate tuple
as directly as we can characterize its membership?

Libkin~\cite{libkin2026declarative} approaches this question
by asking whether Tarski's definition of satisfaction for
first-order logic can be extended to account for multiplicities.
He proposes several requirements (which we will call
\emph{axioms}) for how logical connectives should correspond
to familiar bag operations.
For example, conjunction should express bag \emph{intersection}
when its operands have the same free
variables~\cite[Section~4, condition~(2)]{libkin2026declarative}
and bag \emph{join} when they have different free
variables~\cite[Section~5]{libkin2026declarative}.
He proves that these two requirements are incompatible
in his framework~\cite[Theorem~5.1]{libkin2026declarative}.
His abstract draws the broader conclusion that bag semantics
cannot be declarative.

We see no reason why \emph{answer declarativity} should
require conjunction to express bag intersection.
Even over sets, we can equally well read $R(x)\land S(x)$
as a natural join on $x$.
Over bags, the two readings still agree on \emph{membership}
even when they disagree on \emph{multiplicity}.
We therefore interpret conjunction as a join throughout,
regardless of how many variables its operands share.

When moving from sets to bags, we can no longer take
for granted that familiar Boolean rewrites preserve
multiplicities.
Which ones do depends 
on how we generalize the logical connectives via counting rules.
Consider, for example, the three logically equivalent
formulas $F$, $F\land F$, and $F\lor F$.
Suppose $F$ succeeds $3$ times.
Under the rules we develop below
\cref{eq:bag-qualifier-connectives}, $F\land F$ succeeds
$9$ times and $F\lor F$ just once.
Repeating the very same formula can thus \emph{increase}
its multiplicity under conjunction and \emph{decrease}
it under disjunction.
All three formulas still agree on \emph{whether}
they are satisfied.

What, then, should an extension of Tarski's definition
of satisfaction (\cref{sec:tarski}) preserve?
We propose two axioms:
($i$) \emph{Compositionality.}
Like Libkin~\cite[Section~3]{libkin2026declarative}, we
want to define multiplicities recursively under an \HL{assignment}.
For each connective, we require that the counts of its
operands alone determine the count of the compound formula.
For a quantifier such as $\exists r\in R[F]$, we
combine the counts of its body $F$, one for each
tuple occurrence in $R$.
($ii$) \emph{Recovery of Boolean truth.}
We additionally require that, whatever a formula counts,
its multiplicity be positive exactly when the formula
is true under the same
assignment on the database with duplicates removed.%
\footnote{This requirement already conflicts with the third
of Libkin's axioms for Boolean
connectives~\cite[Section~4, condition~(3)]{libkin2026declarative}.
When $F$ and $G$ have the same free variables, he requires
$F\land\neg G$ to express bag difference.
If $F$ succeeds three times and $G$ twice, bag difference
leaves one copy, even though $F\land\neg G$ is false.}

We show that, under these two axioms,
\emph{bag semantics can be answer-declarative}~(\circled{1}).
The key ingredients were already present in Abstract
Relational Calculus (ARC)~\cite{gatterbauer2026abstract},
which we developed for quite different reasons.
We wanted a common reference language for comparing
relational patterns across query languages, regardless
of their syntax or their choice of set or bag semantics.
Building on this earlier formulation of ARC, we
develop a counting semantics for its \HL{logical
fragment} (without aggregation, recursion, or outer
joins) that satisfies both axioms.

Two choices distinguish the present semantics from
our earlier account~\cite[Sections~2.7 and~2.8]{gatterbauer2026abstract}.
Every bounded existential enumerates, even when
nested, and disjunction tests whether either operand
succeeds.
Our earlier account interpreted a nested existential
as an existence test and identified union with
disjunction.
Suppose the output tuple variable $q$ is the only free
variable of the query body.
To find the multiplicity of a candidate tuple $t$, we
simply ask how often the body is satisfied under the
\HL{assignment} $q\mapsto t$.

We begin by contrasting the domain and tuple perspectives
on relational queries (\cref{sec:tuple perspective})
and distinguishing logical connectives from collection
operators (\cref{sec:collection operators}).
Conjunction illustrates how two different counting rules
can satisfy both axioms (\cref{sec:truth-and-multiplicity}).
We derive our particular counting rules
\cref{eq:bag-qualifier-connectives} 
from additional properties
we wish to preserve (\cref{sec:qualifier-counts}) and
compare them with Libkin's axioms
(\cref{sec:logic-and-bag-operations}).
We then establish both parts of our generalization
of Tarski's semantics (\cref{sec:counts-and-truth}).
First, we prove that our recursive rules determine
a unique multiplicity for every formula in the
fragment under every assignment.
Second, we prove that we recover precisely Tarski's
truth conditions whether we discard duplicates only
at the very end or already in the input and after
each step of the recursion.
Thus, at every step, the answer to \emph{how often}
also tells us \emph{whether}.
We conclude by examining how much freedom we had in
choosing our counting rules
(\cref{sec:choice-of-counting-rules})
and what our findings imply for the two notions
of declarativity (\cref{sec:bag-declarativity-conclusion}).

\subsection{The domain and tuple perspectives on relational queries}
\label{sec:tuple perspective}

We will use two ways of writing relational queries.
To illustrate both, consider the familiar
\emph{$2$-path query} over two relations $R(A,B)$ and $S(B,C)$.
We want all pairs of $A$ and $C$ values connected through
a common value of $B$.

In the \emph{\HA{domain perspective}} (familiar from first-order
logic and commonly used in database theory), variables range
over individual values.
We identify attributes by position.
Since $B$ is the second attribute of $R$ and the first of $S$,
we express the join condition by using the same variable $y$
in both positions.
\begin{equation}
    \arcSet{(x,z)\mid \exists y\,[R(x,y)\land S(y,z)]}.
    \label{eq:2-path DRC}
\end{equation}

In the \emph{\HA{tuple perspective}}, variables range over
entire tuples.
This is a natural choice in the relational model, where
a relation is a set of tuples.
Codd adopted this perspective in his query language
ALPHA~\cite{codd1971database}, based on what we now call
\emph{tuple relational calculus}
(TRC)~\cite[Sections~1 and~3]{codd1972relational}.
Like ALPHA, 
Abstract Relational Calculus
(ARC) refers to attributes by name.%
\footnote{%
Strictly speaking, what variables range over (values or tuples)
and how we identify attributes (by name or position) are two
independent choices~\cite{gatterbauer2026vldbTutorial}.
Codd himself illustrates this distinction nicely.
While ALPHA used attribute names, his formal presentation
of the relational calculus used positions, writing $r[2]$
for the second component of $r$.
He adopted this convention ``for notational and expository
convenience''~\cite[Sections~2.1 and~3.1]{codd1972relational}.}
We express the join condition by comparing the $B$ attributes
of the two tuples, just as we would in SQL (whose design
was itself inspired by Codd's relational
languages~\cite{chamberlin2012early}).
\begin{equation}
    \arcSet{q(A,C)\mid \exists r\in R,\,s\in S
        [r.B=s.B\land q.A=r.A\land q.C=s.C]}.
    \label{eq:2-path TRC}
\end{equation}
Notice that the same equality sign serves two purposes.
The \HA{comparison predicate} $r.B=s.B$ specifies which
input tuples match.
The two \HA{assignment predicates}[assignment predicate]
$q.A=r.A$ and $q.C=s.C$ specify which values appear
in the answer tuple $q$.%
\footnote{%
ARC's stricter notation distinguishes the two roles of
equality by writing $q.A\leftarrow r.A$ for assignment
and $r.B=s.B$ for comparison.
In a Haskell list comprehension, the arrow serves a
different purpose.
The Haskell \HL{generator} \texttt{r <- rs} corresponds
to $r\in R$ in ARC.
For lists of pairs, the counterpart of our two assignment
predicates is the expression \texttt{(fst r, snd s)} in
the head of the comprehension.
Placing the assignment predicates in the body of an ARC
query allows us to keep the head limited to the output
schema and makes query diagrams easier to compose.}
Which perspective admits the more concise representation
may depend on the \HA{modality}.
In text, reusing $y$ in \cref{eq:2-path DRC} saves us
the explicit comparison $r.B=s.B$.
In a diagram, however, a single edge between the two
attributes expresses precisely this
comparison~\cite{gatterbauer2026abstract}.%
\footnote{%
The familiarity of the \HL{domain perspective}
from first-order logic and the economy of its textual
notation may help explain
its popularity among database
theoreticians.
For example, the textbook by Arenas et
al.~\cite[Chapter~3]{ABLMP21} presents relational calculus
entirely from the domain perspective.
And Libkin~\cite[Section~6.3]{libkin2026declarative}
observes that TRC ``is less prominent nowadays, but it
had its time.''
Indeed, the domain formulation 
\cref{eq:2-path DRC}
of our $2$-path query
may well be easier to write and to read
than the 
\setlength{\intextsep}{2pt}
\setlength{\columnsep}{.8em}
\begin{wrapfigure}{r}{0pt}
    \includegraphics[
        width=.17\linewidth,
    ]{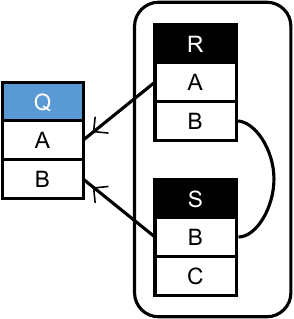}
\end{wrapfigure}
tuple formulation
\cref{eq:2-path TRC}.
But which query representation admits the more concise representation
may depend more so on the \HL{modality} (text vs.~ diagram) than the perspective.
Consider again the join condition in \cref{eq:2-path DRC}.
We could equally well have written
$\exists y,y'\,[R(x,y)\land S(y',z)\land y=y']$.
Reusing $y$ saves us the explicit comparison.
To identify the attributes being compared, the reader
must locate both occurrences of $y$ and determine
their positions within the respective atoms.
In longer queries, these occurrences may be far apart,
giving rise to what cognitive load theory calls
\emph{split attention}~\cite[Presentation slides~52--55]{gatterbauer2026abstract}.
Now consider the diagram on the right.
It shows the very same $2$-path query as
\cref{eq:2-path TRC}, using the diagrammatic notation
of~\cite{gatterbauer2026abstract}.
The comparison predicate $r.B=s.B$ has a symbol
of its own, a single edge connecting the two
attributes.
Interestingly, the very comparison we omit for
economy in text may be the most economical way
to express the join in a diagram.
In a world in which machines increasingly write
queries and humans check them, we may well need
to revisit what makes a query representation
economical for a given
task~\cite{DBLP:journals/debu/GatterbauerDJR22}.\par}

Suppose the two input relations are sets,
\[
\begin{aligned}
    R(A,B)&=\arcSet{(a,1),(a,2),(b,3)},\\
    S(B,C)&=\arcSet{(1,c),(2,c),(3,d)}.
\end{aligned}
\]
Consider the simple question of whether $(a,1)$
belongs to $R$.
In the \HL{domain perspective}, an \HA{assignment}
(or \emph{valuation}) $\eta$
supplies the two values separately, one for
each variable.
For convenience, we extend assignments to tuples
of variables componentwise, writing
$\eta(x,y)=(a,1)$ for $\eta(x)=a$ and $\eta(y)=1$.
In the \HL{tuple perspective}, it assigns the entire
tuple to a single variable.
\[
\begin{array}{@{}lll@{}}
    \toprule
    \text{Perspective} & \text{Assignment}
        & \text{Membership test}\\
    \midrule
    \text{Domain}
        & \eta(x,y)=(a,1)
        & R(x,y)\\
    \text{Tuple}
        & \eta(q)=\langle A{:}a,B{:}1\rangle
        & \exists r\in R[r.A=q.A\land r.B=q.B]\\
    \bottomrule
\end{array}
\]
In the second row, the assignment fixes $q$,
while $r$ ranges over $R$.
The two comparisons ask whether $r$ agrees with
$q$ on both attributes.

Under set semantics, the two representations of the answer
to our original 2-path query are
\[
\begin{aligned}
    \text{By position}\quad
        &\arcSet{(a,c),(b,d)},\\
    \text{By name}\quad
        &\arcSet{\langle A{:}a,C{:}c\rangle,
                 \langle A{:}b,C{:}d\rangle}.
\end{aligned}
\]
Exchanging the positions in $(a,c)$ gives a different pair,
$(c,a)$.
But we can write the attributes of a named tuple in either
order,
$\langle A{:}a,C{:}c\rangle=\langle C{:}c,A{:}a\rangle$.

Now consider how often each pair qualifies.
For $\eta(x,z) = (a,c)$,
there are two choices of $y$, namely $y=1$ and $y=2$.
For $(b,d)$ there is just one, namely $y=3$.
Since neither input contains duplicates, each successful
choice of $y$ corresponds to exactly one pair of matching
input tuples.

Keeping the inputs fixed, let's now interpret the query
over bags.
Counting each matching pair once gives
\[
    \arcBag{(a,c),(a,c),(b,d)}.
\]
In relational algebra terms, the duplicate arises when
we project away $B$.
The two join tuples $(a,1,c)$ and $(a,2,c)$ both become $(a,c)$.

\subsection{Logical connectives and collection operators}
\label{sec:collection operators}

In the preceding example, two matching pairs contributed
two copies of $(a,c)$.
Should two successful comparisons on a \emph{single}
input tuple also contribute two copies?

Consider the tuple $r=(a,1)$ in $R$.
It satisfies both comparisons $r.A=a$ and $r.B=1$.
A \emph{\HA{filter}} decides whether to keep each input
occurrence.
Even though both comparisons succeed, the filter
\[
    r.A=a\lor r.B=1
\]
keeps this occurrence just once, as does the familiar
SQL clause \texttt{where r.A = 'a' or r.B = 1}.

Consider instead a second query that selects the tuples
satisfying $r.A=a$ and, separately, those satisfying $r.B=1$.
Combining the two results with \texttt{union all} gives us
now two copies of $(a,1)$, one from each selection.
The difference lies in what we combine.
In the first query, we combine two conditions on the
same tuple.
In the second, we combine two collections of tuples.

We call a condition on the current \HL{assignment}
a \emph{\HA{qualifier}}.
In our example, the assignment fixes $r$ to $(a,1)$.
Each \HL{comparison}[comparison predicate] above is a qualifier, as is their
disjunction.
Under both set and bag semantics, a comparison succeeds
at most once for a given assignment.
Other qualifiers can have several matches.
For example, return to the candidate answer $q=(a,c)$
of the preceding subsection and consider the qualifier
\[
    \exists r\in R[r.A=q.A].
\]
Here $q$ is fixed and $r$ ranges over $R$.
Two tuples in $R$ have the same $A$ value as $q$,
namely $(a,1)$ and $(a,2)$.
Under set semantics, we ask \emph{whether} there is
a match.
Under our bag semantics, we ask \emph{how many}.

We call $\land$, $\lor$, $\neg$, and $\rightarrow$
\emph{\HA{qualifier connectives}}.
They generalize the familiar \emph{logical connectives}
to qualifiers that can have multiplicities.
\emph{\HA{Collection operators}[collection operators]},
such as \HL{additive union}[bag union], intersection,
\HL{difference}, and join, take entire collections
of tuples as inputs.
A logical connective may express a collection operator.
For example, as we saw earlier, conjunction can
express a natural join.

Over sets, selecting with a disjunction and taking the
union of the two selections give the same result.
As our example shows, this equivalence fails for additive
union over bags.
We therefore distinguish the two operations throughout,
departing from our earlier treatment of union as
disjunction~\cite[Section~2.8]{gatterbauer2026abstract}.

Interestingly, knowing that the filter should \emph{keep}
$(a,1)$ exactly once leaves open whether the disjunction
itself should \emph{succeed} once or twice.
We could let disjunction add the contributions of the
two successful comparisons, giving $1+1=2$, and let
the filter test whether this count is positive.
Alternatively, disjunction itself could return $1$
whenever at least one disjunct succeeds and $0$ otherwise.
The difference lies in where we turn two successes
into one.
Both rules determine the count of a disjunction from the
counts of its disjuncts alone, and both recover Boolean truth.
Even under our two axioms, agreeing on \emph{when} a
formula should succeed leaves open \emph{how often}
it should succeed.

Once we have chosen how to count conjunction and negation,
we can define disjunction by De Morgan's law.
As we show in \cref{sec:qualifier-counts}, our choices
give us precisely the second rule above.
We turn first to conjunction, for which join and
intersection suggest two different counts.

\subsection{Truth and multiplicity under an assignment}
\label{sec:truth-and-multiplicity}

Consider two unary relations $R(A)$ and $S(A)$.
Recall that under set semantics,
\(
    R\bowtie S = R\cap S.
\)
We can therefore read the formula $R(x)\land S(x)$ as
describing either a \emph{natural join} on $A$ or an
\emph{intersection}.

Suppose now that $R$ and $S$ are bags,
\[
    R(A)=\arcBag{(a),(a),(a)},
    \qquad
    S(A)=\arcBag{(a),(a)}.
\]
If we extend the notion of satisfaction from truth values
to multiplicities, \emph{how many times} should we say
that $a$ satisfies $R(x)\land S(x)$?
The two readings suggest different answers.
The natural join $R\bowtie S$ counts matching pairs.
Each of the $3$ occurrences in $R$ matches both occurrences
in $S$, giving $3\cdot 2=6$ copies of $(a)$.
The intersection $R\cap S$ keeps as many copies of $(a)$
as the two bags have in common, namely $\min(3,2)=2$.

Both counts are positive, so both readings agree that
$a$ satisfies $R(x)\land S(x)$.
Before we can say \emph{how often}, we need to decide
\emph{what to count}.

\subsubsection{Satisfaction according to Tarski}
\label{sec:tarski}
Like Libkin~\cite[Section~1]{libkin2026declarative},
we take Tarski's recursive definition of
\emph{satisfaction} as our starting
point~\cite[Section~3, Definition~22, pp.~192--194]{tarski1956truth}.
We follow its formulation for relational structures
by Tarski and Vaught~\cite[Definition~1.1]{tarski1957arithmetical}.
In database terms, we ask whether a formula $F$
is true in a database $D$ under an
\emph{\HL{assignment}} (or \emph{valuation}) $\eta$.
The assignment supplies values for the
\emph{free variables} of $F$.%
\footnote{Tarski's original definition appeared
in Polish in 1933.
We cite the English translation of the expanded
German version.
Interestingly, Tarski's original formulation uses
negation, disjunction, and universal quantification.
The later formulation for relational structures
by Tarski and Vaught~\cite[Definition~1.1]{tarski1957arithmetical}
uses negation, conjunction, and existential
quantification, precisely the operations from
which we will develop our counting semantics.
Over sets, these choices are interdefinable
by familiar Boolean equivalences.
Over bags, as we shall see, the choice of starting
point deserves closer attention.}

In the \HL{domain perspective}, saying that $a$ satisfies
$R(x)\land S(x)$ is shorthand for saying that the formula
holds under the assignment $\eta(x)=a$.
For sets $R$ and $S$, we have
\[
\begin{aligned}
    (D,\eta)\models R(x)\land S(x)
    &\quad\Longleftrightarrow\quad
    (D,\eta)\models R(x) \text{ and } (D,\eta)\models S(x)\\
    &\quad\Longleftrightarrow\quad
    (a)\in R \text{ and } (a)\in S.
\end{aligned}
\]
The first equivalence illustrates the \emph{recursive step}.
To determine whether an assignment satisfies a conjunction,
we ask whether it satisfies each of its conjuncts.
The second equivalence gives us the \emph{base case}.
For a relational atom, we simply test membership.

For $\neg F$, we ask whether $F$ fails under the same
assignment.
For $\exists y\,[F]$, we keep the values of the other
variables fixed and ask whether some choice of $y$
makes $F$ true.

Return to the $2$-path query in 
\cref{eq:2-path DRC}
on the binary relations $R(A,B)$ and $S(B,C)$.
For the candidate $(a,c)$, we fix $x=a$ and $z=c$.
The variable $y$ is bound in the query body
$\exists y\,[R(x,y)\land S(y,z)]$
but free in the subformula $R(x,y)\land S(y,z)$.
Both $y=1$ and $y=2$ make this subformula true.
The existential remembers only that \emph{some} choice worked.
Removing $(a,2)$ from $R$ reduces the number of matches
from $2$ to $1$, yet the existential remains true because
$y=1$ still works.

\subsubsection{From satisfaction to multiplicity}
\label{sec:formula-multiplicity}

Return now to our unary relations $R(A)$ and $S(A)$.
Under set semantics, we can write the query for their
common values in ARC as
\[
    \arcSet{q(A)\mid \exists r\in R,\,s\in S
        [r.A=s.A\land q.A=r.A]}.
\]
The \HL{comparison predicate} $r.A=s.A$ specifies which
input tuples match.
The \HL{assignment predicate} $q.A=r.A$ tells us which
value to return.

Notice what happens when we fix the candidate answer $q=(a)$.
The very same assignment predicate now requires that $r.A=a$.
Together, the two equalities require that $r.A=s.A=a$.
Under set semantics, we ask \emph{whether} there is such a pair.
We now keep the candidate fixed and ask \emph{how often}
it qualifies.

Libkin~\cite[Section~3]{libkin2026declarative} writes
$(D,\eta)\models_n F$ when $F$ is satisfied $n$ times.
We write
\[
    c_{D,\eta}(F)=n
\]
to emphasize that the formula, the database, and the
assignment together determine this
\emph{\HA{multiplicity}[multiplicity]}.
When the database is clear from context, we write
$c_\eta(F)$.
When the assignment is clear as well, we write $c(F)$.

We use the same letter $c$ to count occurrences of
tuples in bags.
For a fixed candidate tuple $t$, we write $c_t(T)$
for the number of times $t$ occurs in a bag $T$,
whether $T$ is an input relation or the result of
a query.
A bag $T$ is thus completely characterized by the
function $t\mapsto c_t(T)$~\cite[Definition~3.1]{green2007provenance}.%
\footnote{The connection between the two uses of $c$
will become even closer in \cref{sec:qualifier-counts}.
There we represent the value of a qualifier under
a given assignment by a bag $B$ of empty tuples.
The number of times the qualifier succeeds is then
precisely the multiplicity of the empty tuple in
that bag, i.e., $c_{D,\eta}(F)=c_{()}(B)$.}

To see how the two counts relate, return to our
unary bags $R$ and $S$ and fix the candidate tuple
$t=\langle A{:}a\rangle$.
Under the \HL{assignment} $\eta=\{q\mapsto t\}$,
we can test for the same tuple in either bag.
Each comparison contributes $1$ if it succeeds
and $0$ otherwise.
In our bag interpretation, the quantifier $\exists$ adds these
contributions, one for each occurrence in the input.
\[
\begin{array}{@{}lll@{}}
    \toprule
    \text{Qualifier} & \text{Count under }\eta=\{q\mapsto t\}
        & \text{Multiplicity of }t=\langle A{:}a\rangle\\
    \midrule
    F=\exists r\in R[r.A=q.A]
        & c_\eta(F)=1+1+1=3 & c_t(R)=3\\
    G=\exists s\in S[s.A=q.A]
        & c_\eta(G)=1+1=2   & c_t(S)=2\\
    \bottomrule
\end{array}
\]
In both rows, the assignment tells us \emph{which tuple}
to look for and the qualifier tells us \emph{where
to look}.
The three copies of $(a)$ in $R$ give us a single
candidate tuple, a single assignment to $q$, and
three matches for $F$.

So far, we have counted occurrences of $t$ in an
input bag.
The same idea applies when the bag is itself the
result of a query.

Suppose a query $Q$ returns the tuple variable $q$
and $q$ is the only free variable of its body $F$.
For any candidate tuple $t$, we have
\[
    c_t(Q(D))=c_{D,\eta}(F)
    \qquad\text{where }\eta=\{q\mapsto t\}.
\]
The left-hand side asks how often $t$ occurs in the
result of $Q$ on $D$.
The right-hand side asks how often the query body
is satisfied with $q$ fixed to $t$.

The query body thus directly characterizes the
multiplicity of each candidate answer, without
requiring us to first compute the complete result.
This is precisely what we mean by
\emph{answer declarativity}~(\circled{1}).

\subsubsection{What the two axioms leave open}
We now know how often $F$ and $G$ succeed separately.
For $F\land G$, we still have two plausible counts, $6$ and $2$.
To see why, let $m=c(F)$ and $n=c(G)$ for any two formulas
evaluated under the same assignment on the same database.
Our two axioms take the following form for conjunction.

\begin{enumerate}
    \addtolength{\itemsep}{0.5em}
    \providecommand{\itemmath}[1]{\par\nobreak\smallskip
        \noindent\(\displaystyle #1\)\par\nobreak\smallskip}

    \item \emph{\HA{Compositionality}[compositionality].}
    The counts of the two conjuncts must suffice to
    determine the count of the conjunction.
    We require a \emph{single} function $g$ such that
    \itemmath{c(F\land G)=g(m,n).}
    Whenever the two counts are $3$ and $2$, the rule must
    give the same answer, whatever the formulas, database,
    or assignment.
    This is stricter than Libkin's initial formulation,
    which allows the combining function to depend on
    $D$ and $\eta$ as well~\cite[Section~3]{libkin2026declarative}.

    \item \emph{\HA{Recovery of Boolean truth}[recovery of Boolean truth].}
    A conjunction is true exactly when both conjuncts are true.
    Since a positive count represents truth, we require
    \itemmath{g(m,n)>0\quad\Longleftrightarrow\quad m>0\land n>0.}
\end{enumerate}

Multiplication (join) and minimum (intersection) both
depend only on the two counts.
Both also recover Boolean truth, since for all natural
numbers $m$ and $n$,
\[
    m\cdot n>0
    \quad\Longleftrightarrow\quad
    m>0\land n>0
    \quad\Longleftrightarrow\quad
    \min(m,n)>0.
\]
Our two axioms thus give us no reason to prefer
one rule over the other.

\subsubsection{What a successful filter should preserve}
\label{sec:filter-preservation}

To distinguish the two rules, consider a \HL{filter}
that every occurrence passes.
Return to our original conjunction $R(x)\land S(x)$
and replace $S(x)$ by the comparison $x=a$.
We are now asking for all tuples in $R$ whose $A$
value is $a$.

\begin{figure}[t]
  \centering
\setlength{\tabcolsep}{0pt}
\begin{tabular}{l@{\qquad\qquad}c@{\;}c@{\;}c
                  @{\qquad\qquad}c@{\;}c@{\;}c}
    & \multicolumn{3}{c@{\qquad\qquad}}{\textit{Domain}, $x=a$}
    & \multicolumn{3}{c}{\textit{Tuple}, $q=(a)$}\\[8pt]

    \begin{tabular}[t]{l}Original\\conjunction\end{tabular}
    & $R(x)$ & $\land$ & $S(x)$
    & $\underbrace{\exists r\in R[r.A=q.A]}_{c(F)=\mathbf{3}}$
    & $\land$
    & $\underbrace{\exists s\in S[s.A=q.A]}_{c(G)=\mathbf{2}}$\\[4pt]

    &&& \textcolor{red}{$\big\downarrow$}
    &&& \textcolor{red}{$\big\downarrow$}\\[4pt]

    \begin{tabular}[t]{l}Conjunction\\with a filter\end{tabular}
    & $R(x)$ & $\land$
    & \textcolor{red}{$(x=a)$}
    & $\underbrace{\exists r\in R[r.A=q.A]}_{c(F)=\mathbf{3}}$
    & $\land$
    & \textcolor{red}{%
        $\underbrace{(q.A=a)}_{c(q.A=a)=\mathbf{1}}$}\\[2pt]

    &&&& \multicolumn{3}{c}{%
        \begin{tikzpicture}
            \draw (0,0) -- (0,-.7em) coordinate (fork);
            \draw[->] (fork) -| (-4.6em,-1.5em);
            \draw[->] (fork) -| ( 4.6em,-1.5em);
        \end{tikzpicture}%
    }\\[1pt]

    \multicolumn{4}{c@{\qquad\qquad}}{Input bag $R$}
        & Multiplication
        && Minimum\\[2pt]
    \multicolumn{4}{c@{\qquad\qquad}}{$c_{(a)}(R)=\mathbf{3}$}
        & $3\cdot 1=\mathbf{3}$
        && $\min(3,1)=\mathbf{1}$\\[3pt]
    \multicolumn{4}{c@{\qquad\qquad}}{$\arcBag{(a),(a),(a)}$}
        & $\arcBag{(a),(a),(a)}$
        && $\arcBag{(a)}$
\end{tabular}%
  \caption{\cref{sec:filter-preservation}: 
  A successful filter should preserve all three
occurrences of $(a)$.
Multiplication gives $3\cdot1=3$, whereas minimum
gives $\min(3,1)=1$.
The two formulations above express the same filter
from the domain and tuple perspectives}
  \label{Fig_filter-preservation}
\end{figure}
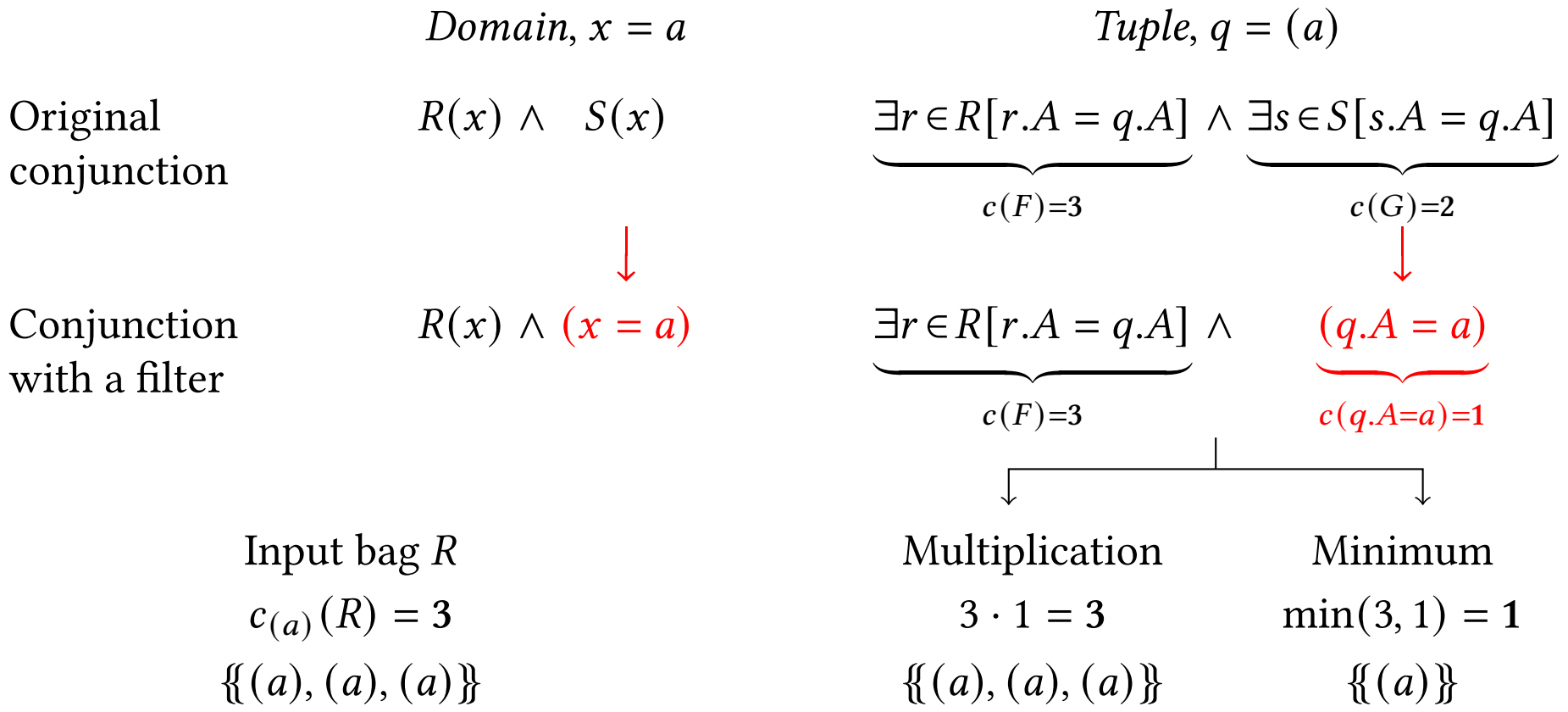

The arrows in
\cref{Fig_filter-preservation}
show this substitution in both the
\HL{domain perspective} and the \HL{tuple perspective}.
In the latter, $F\land G$ becomes $F\land(q.A=a)$.
For the fixed candidate $q=(a)$, the first conjunct $F$
still has three matches in $R$.
The count of the second conjunct drops from $2$ to $1$.
Whereas $G$ has two matches in $S$, the comparison
$q.A=a$ succeeds just once.
All three copies of $(a)$ pass the filter.
Multiplication keeps all three.
Minimum would leave just one.

We therefore introduce an additional requirement,
which we call \emph{\HA{filter preservation}}.
Conjoining a qualifier with a successful comparison
should preserve its multiplicity, regardless of
the order of the conjuncts.
\begin{equation}
    \label{eq:filter-preservation}
    g(m,1)=g(1,m)=m.
\end{equation}
This requirement rules out minimum.
It tells us how to combine $3$ and $1$, but still
leaves open how to combine $3$ and $2$.

In \cref{sec:qualifier-counts}, we add a second
requirement.
A conjunct that does not depend on the enumerated
variable should move freely across enumeration
without changing the count.
In our example, $F$ does not depend on $s$.
We can therefore move it inside the enumeration
over $S$,
\[
    F\land\exists s\in S[s.A=q.A]
    \quad\leadsto\quad
    \exists s\in S[F\land(s.A=q.A)].
\]
Each of the two occurrences in $S$ now gives us
precisely the filter case we have just settled.
By \cref{eq:filter-preservation},
\[
    g(3,2)=g(3,1)+g(3,1)=3+3=6.
\]
As we show next, together these two requirements
force conjunction to multiply counts for
\emph{every} $m$ and $n$.

\subsection{The algebra of nullary bags}
\label{sec:qualifier-counts}

Abstract Relational Calculus (ARC) extends
\HL{Tuple Relational Calculus}[tuple perspective] (TRC)
with grouping and aggregation and allows the same query
to be interpreted over sets or bags~\cite[Sections~2.1, 2.5
and~2.7]{gatterbauer2026abstract}.

Recall our two qualifiers from \cref{sec:formula-multiplicity}.
Once we fix $q=(a)$, we already know which tuple to look for.
The \HL{qualifier} has no further attribute values to supply.
It need only tell us \emph{whether} the candidate qualifies
under set semantics and \emph{how often} under bag semantics.

We can represent both answers using relations with no attributes.
There is just one possible tuple, the \HA{empty tuple} $()$.
Under set semantics, we obtain either the empty set $\emptyset$
(false) or the singleton set $\{()\}$ (true).
Under bag semantics, a \emph{\HA{nullary bag}} can contain
any number of copies of the empty tuple,
\[
    B_n=\underbrace{\arcBag{(),\ldots,()}}_{n\text{ copies}},
    \qquad n\in\mathbb N=\{0,1,\ldots\}.
\]
Thus $B_0$ is empty and $B_1$ contains one empty tuple.

For our running example, fixing $q=(a)$ gives
\[
\begin{array}{@{}lcc@{}}
    \toprule
    \text{Qualifier}
    &\text{Set semantics}
    &\text{Bag semantics}\\
    \midrule
    F=\exists r\in R[r.A=q.A]
    &\{()\}&B_3=\arcBag{(),(),()}\\
    G=\exists s\in S[s.A=q.A]
    &\{()\}&B_2=\arcBag{(),()}\\
    \bottomrule
\end{array}
\]
Both qualifiers are true.
Under bag semantics, the number of times a qualifier succeeds
is precisely the multiplicity of the empty tuple in the
corresponding bag,
\[
    c(F)=c_{()}(B_3)=3,
    \qquad
    c(G)=c_{()}(B_2)=2.
\]

How should logical connectives combine these nullary bags?

\subsubsection{How should conjunction generalize to bags?}

Recall the function $g$ from
\cref{sec:truth-and-multiplicity} that combines the counts
of two conjuncts.
In our new notation,
\[
    B_m\land B_n=B_{g(m,n)}.
\]
Since a successful comparison evaluates to $B_1$,
filter preservation \cref{eq:filter-preservation}
becomes
\[
    B_m\land B_1=B_1\land B_m=B_m.
\]
This determines conjunction whenever one operand has
multiplicity $1$.
Together with one familiar rewrite, it determines conjunction
for \emph{all} multiplicities.

In $\exists s\in S[H]$, we call $s\in S$ the
\emph{\HA{binding}}.
The \emph{\HA{binder}} $\exists s\in S$ introduces $s$
in the body $H$, which forms its \emph{\HA{scope}}.
During \emph{\HA{enumeration}}, the binding acts as a
\emph{\HL{generator}}, supplying a value for $s$ once per
occurrence in $S$.
Each occurrence contributes the count of $H$ under the
corresponding assignment.
Enumeration adds these contributions.

Suppose $s$ is not free in $F$.
Should it matter whether we apply $F$ once to the result
of enumeration or separately to each occurrence?
We require both expressions to give the same count,
\begin{equation}
\boxed{    
    F\land\bigl(\exists s\in S[H]\bigr)
    \equiv \exists s\in S[F\land H].
    \label{eq:move-independent-condition}
}
\end{equation}

Let us generalize the argument at the end of
\cref{sec:filter-preservation}.
Suppose $R$ contains $m$ copies of $(a)$ and $S$ contains
$n$ copies of $(a)$.
Keep $q=(a)$ fixed.
Taking $H$ to be the comparison $s.A=q.A$ gives
\[
    F\land G
    \equiv
    \exists s\in S[F\land(s.A=q.A)].
\]
The left-hand side evaluates to $B_m\land B_n$.
On the right, every comparison succeeds, and every choice
of $s$ leaves the count of $F$ at $m$.
Each occurrence therefore contributes $B_m\land B_1=B_m$.
By filter preservation,
\[
    g(m,n)
    =\sum_{i=1}^{n}g(m,1)
    =\sum_{i=1}^{n}m
    =m\cdot n.
\]
This also covers $n=0$, when the sum is empty.

Since $m$ and $n$ were arbitrary, compositionality forces
the same rule for every pair of qualifiers,
\[
    B_m\land B_n=B_{m\cdot n}.
\]
Conversely, multiplication distributes over finite sums,
so \cref{eq:move-independent-condition} holds for arbitrary
$F$ and $H$ whenever $s$ is not free in $F$.

Notice that we have recovered precisely the natural join
of two nullary bags.
With no attributes to compare, every pair matches and
contributes one copy of $()$.

\subsubsection{How should negation generalize to bags?}

Negation should succeed once on an empty bag, and a qualifier
and its negation should never succeed together.
Thus
\[
    \neg B_0=B_1,
    \qquad B_n\land\neg B_n=B_0.
\]
If $\neg B_n=B_k$, the second requirement gives $n\cdot k=0$.
For $n>0$ this forces $k=0$.

We will use two tests on counts, one for
\emph{\HA{absence}} ($\bar h$) and one for
\emph{\HA{presence}} ($h$),
\[
    \bar h(n)=\mathbf{1}[n=0],
    \qquad h(n)=\mathbf{1}[n>0].
\]
Here $\mathbf{1}[P]$ is the \emph{indicator} of $P$,
taking the value $1$ when $P$ holds and $0$ otherwise,
a variant of the \emph{Iverson bracket}.%
\footnote{Iverson~\cite[p.~11]{iverson1962programming} originally
used parentheses for this purpose.
Knuth~\cite[Section~1]{knuth1992two} advocates writing simply $[P]$,
in part to distinguish this use from the many other uses of
parentheses in mathematical expressions.
For much the same reason, we add the explicit indicator symbol
$\mathbf{1}$, familiar from probability and statistics.
We already use square brackets extensively to delimit scopes,
reserving parentheses for grouping expressions and enclosing
function arguments.}

We call $h(n)$ the \emph{\HA{support}} of the count $n$
and use the letter $h$ in anticipation of its role as a
homomorphism in \cref{sec:counts-and-truth}.
We also apply $h$ to bags.
Applying $h$ to the multiplicity of each tuple in $R$
gives the set $h(R)$ of distinct tuples in $R$.

Writing $\neg F$, $\neg B_n$, and $\bar h(n)$ helps us
distinguish a formula, its interpretation as a nullary bag,
and the corresponding count.

Libkin and Wong~\cite[Section~4]{libkinWong1997query}
use the same absence test on bags of empty tuples.
Both tests also occur in the natural-number interpretation
of U-semirings~\cite[Section~3.1]{chu2018axiomatic}.
Chu et al.\ call the absence test $\operatorname{not}(n)$
\emph{negation} and the presence test $\lVert n\rVert$
\emph{squash}.
They use the former to model SQL's \texttt{not exists}
and the latter to model \texttt{distinct}.

We call the nullary bags together with the following
operations the
\emph{\HA{algebra of nullary bags}[nullarybagalgebra]}.%
\footnote{An algebra consists of a nonempty set of objects
together with a family of operations on them~\cite[Chapter~II,
Definition~1.3]{burris1981course}.
Strictly speaking, we should distinguish a logical connective
$\land$ from the operation $\land^{\mathcal A}$ interpreting
it in an algebra $\mathcal A$.
For example, $F\land G$ is a formula, whereas
$B_m\land^{\mathcal A}B_n$ is a nullary bag.
We omit the superscript whenever the interpretation is clear.
This distinction between a symbol and its interpretation
underlies the separation of \emph{syntax} and
\emph{\HA{semantic conventions}} advocated in the
tutorials~\cite[Section~2]{gatterbauer2026vldbTutorial}.
It allows us to interpret the same ARC expression under
either set or bag semantics.}
We take conjunction and negation as primitives and define
disjunction and implication in terms of them.
\begin{equation}
\boxed{\begin{aligned}
    B_m\land B_n
        &=B_{m\cdot n},\\
    \neg B_n
        &=B_{\bar h(n)},\\
    B_m\lor B_n
        &\coloneqq\neg(\neg B_m\land\neg B_n)
        =B_{h(m+n)},\\
    B_m\rightarrow B_n
        &\coloneqq\neg(B_m\land\neg B_n)
        =B_{\bar h(m\cdot\bar h(n))}.
\end{aligned}}
\label{eq:bag-qualifier-connectives}
\end{equation}
All four rules agree with Boolean logic on $B_0$ and $B_1$.
For larger counts, double negation has an interesting effect,
it eliminates duplicates:
\[
    \neg\neg B_n=B_{\bar h(\bar h(n))}=B_{h(n)}.
\]

\begin{example}[Reading the notation]
\label{ex:reading-bag-counts}
Return to our original example with
$h(R)=h(S)=\{(a)\}$.
At $q=(a)$, the qualifiers $F$ and $G$ evaluate to
$B_3$ and $B_2$, respectively.
Their conjunction evaluates to $B_6$.
Thus
\[
\begin{aligned}
    c(F\land G)&=3\cdot 2=6,\\
    c(\neg(F\land G))&=\bar h(6)=0,\\
    c(\neg\neg(F\land G))&=h(6)=1.
\end{aligned}
\]
There are six matching pairs.
The test for absence fails, and the test for presence
succeeds once.
\end{example}

\subsection{From sets to bags}
\label{sec:logic-and-bag-operations}

Which familiar set identities survive the transition to bags?
We revisit the three incompatibilities established in Libkin's
Theorems~4.1 and~5.1~\cite{libkin2026declarative}, temporarily
setting aside their implications for declarativity.
Throughout this subsection, we use the domain perspective and
a single database instance consisting of two bags of binary tuples,
\[
    R=\arcBag{(a,b),(a,b),(a,b)},
    \qquad
    S=\arcBag{(a,b),(a,b)}.
\]

\subsubsection{Intersection and join.}
Over sets, we can read all three conjunctions below as
natural joins.
The shared variables tell us which attributes must agree.
The last column gives the corresponding bag operation under
Libkin's axioms~\cite[Section~5]{libkin2026declarative}.
\[
    \begin{array}{lll}
        \toprule
        \text{Formula} & \text{Shared variables}
            & \text{Bag operation}\\
        \midrule
        R(x,y)\land S(x,y) & x,y & \text{Intersection}\\
        R(x,y)\land S(x,z) & x   & \text{Natural join}\\
        R(x,y)\land S(z,w) & \text{None} & \text{Cartesian product}\\
        \bottomrule
    \end{array}
\]

Consider the first two rows.
Replacing $S(x,y)$ by $S(x,z)$ leaves only $x$ in common.
The first attributes must still agree, but the second
attributes may now differ.
Accordingly, a candidate answer is now a triple $(x,y,z)$
instead of a pair $(x,y)$.

The key observation is that we can view \emph{both} atoms
as conditions on the same triple.
$R(x,y)$ places no restriction on $z$, and $S(x,z)$
places no restriction on $y$.
Over sets, the second conjunction thus also describes
an intersection, this time of two sets of triples.

\subsubsection{Expressing a join as an intersection}
Consider again $R(x,y)\land S(x,z)$.
Temporarily ignore multiplicities and let the domain be
$\mathcal D=\{a,b\}$.
Both relations then contain the single tuple $(a,b)$.

We can then interpret both atoms as conditions on triples $(x,y,z)$.
Since $R(x,y)$ places no restriction on $z$, we can extend
each tuple of $R$ with every possible value of $z$.
In relational algebra, this amounts to taking the Cartesian
product of $R$ with $\mathcal D(z)$.
Similarly, we extend $S(x,z)$ with all possible values of $y$.

The following tables show the added values in gray and
highlight the tuples satisfying both conditions in light blue.
\[
\begingroup
\setlength{\tabcolsep}{5pt}
\renewcommand{\arraystretch}{1.15}
\newcommand{\grayval}[1]{\textcolor{black!45}{#1}}
\newcommand{\grayheader}[1]{\cellcolor{gray!15}$#1$}
\newcommand{\bluecell}[1]{\cellcolor{blue!10}$#1$}
\begin{array}{ccccc}
    R(x,y)\times\mathcal D(z)
    && S(x,z)\times\mathcal D(y)
    && R(x,y)\bowtie S(x,z)
    \\[-3mm]
    \begin{tabular}[t]{|c|c|c|}
        \hline
        \grayheader{x} &
        \grayheader{y} &
        \grayheader{\grayval{z}} \\
        \hline
        $a$ & $b$ & $\grayval{a}$ \\
        \bluecell{a} &
        \bluecell{b} &
        \bluecell{\grayval{b}} \\
        \hline
    \end{tabular}
    & \raisebox{-1.2em}{$\cap$} &
    \begin{tabular}[t]{|c|c|c|}
        \hline
        \grayheader{x} &
        \grayheader{\grayval{y}} &
        \grayheader{z} \\
        \hline
        $a$ & $\grayval{a}$ & $b$ \\
        \bluecell{a} &
        \bluecell{\grayval{b}} &
        \bluecell{b} \\
        \hline
    \end{tabular}
    & \raisebox{-1.2em}{$=$} &
    \begin{tabular}[t]{|c|c|c|}
        \hline
        \grayheader{x} &
        \grayheader{y} &
        \grayheader{z} \\
        \hline
        \bluecell{a} &
        \bluecell{b} &
        \bluecell{b} \\
        \hline
    \end{tabular}
\end{array}
\endgroup
\]
The only triple common to both extended relations is $(a,b,b)$,
precisely the tuple produced by the join.
More generally, under set semantics,
\[
    R(x,y)\bowtie S(x,z)
    =
    \bigl(R(x,y)\times\mathcal D(z)\bigr)
    \cap
    \bigl(S(x,z)\times\mathcal D(y)\bigr).
\]

\subsubsection{Why this identity fails over bags}
Now restore the original multiplicities.
The highlighted triple $(a,b,b)$ occurs $3$ times in the
first table and $2$ times in the second.
Their intersection therefore contains $2$ copies,
whereas the join produces $6$.

For this particular example, we could easily rescue the
identity by adjusting the multiplicities when extending
the two relations.
Simply assign the highlighted triple a multiplicity of $6$
in each table.
Their intersection would then give us exactly the desired
$6$ copies.

Libkin~\cite[Theorem~5.1]{libkin2026declarative} shows why
no such adjustment works in general.
The difficulty is that we must extend each operand
\emph{independently} of the other.

To see what this means, consider all four ways of joining
our two relations on their first attribute.
The table on the left gives the multiplicity of $(a,b,b)$
in each join.
On the right, we attempt to reproduce these multiplicities
by taking the minimum of an adjusted multiplicity for
each row and column.

Consider, for example, the bottom row.
The extended multiplicity of $S(x,y)$ must be the same
whether we pair it with $R(x,z)$ or with $S(x,z)$.
A single number must therefore serve the entire row.
The same reasoning applies to each column.
\[
    \begin{array}{c|cc}
        \toprule
        \land & R(x,z) & S(x,z)\\
        \midrule
        R(x,y) & 3\cdot3=9 & 3\cdot2=6\\
        S(x,y) & 2\cdot3=6 & 2\cdot2=4\\
        \bottomrule
    \end{array}
    \qquad
    \begin{array}{c|cc}
        \toprule
        \min & ? & \textcolor{blue!75!black}{\geq 6}\\
        \midrule
        ? & 9 & \textcolor{blue!75!black}{\boldsymbol{6}}\\[3pt]
        \textcolor{blue!75!black}{\geq 6}
            & \textcolor{blue!75!black}{\boldsymbol{6}}
            & \textcolor{red!80!black}{\boxed{\boldsymbol{4}}}\\
        \bottomrule
    \end{array}
\]
Every entry on the right must be the smaller of its row and
column labels.
Since both the bottom row and the right column contain a $6$,
both labels must be at least $6$.
Their minimum can therefore never be $4$.
Thus there are no two functions $f$ and $g$ such that
\begin{equation}
    \min\bigl(f(m),g(n)\bigr)=m\cdot n
    \label{eq:min-product-incompatibility}
\end{equation}
for all natural numbers $m$ and $n$.
Even restricting both inputs to $2$ and $3$ already makes
this impossible.

Our interpretation of conjunction avoids this incompatibility
by consistently counting matching pairs.
The shared variables determine which occurrences can be paired.
The multiplicities of matching occurrences are always combined
by multiplication.

\subsubsection{Difference and negation.}

Over sets, the \HL{difference} $R\setminus S$ contains precisely the
tuples satisfying
\[
    R(x,y)\land\neg S(x,y).
\]

Over bags, the two interpretations can disagree even on
\emph{membership}.
Bag difference keeps a tuple whenever it occurs \emph{more often}
in $R$ than in $S$.
Under our interpretation, the formula keeps a tuple from $R$
only if it is \emph{absent} from $S$.
In our example, \HL{bag difference}[difference] $R\setminus S$ therefore leaves $1$ copy of
$(a,b)$, whereas the formula 
$R(x,y)\land\neg S(x,y)$
rejects all $3$ copies.

Libkin~\cite[Theorem~4.1]{libkin2026declarative} shows that,
once we require conjunction to express bag intersection,
no choice of negation can restore the familiar set identity
in general.

To see why, keep the right operand $S$ fixed.
\HA{Bag difference}[difference] specifies how many copies we \emph{remove}.
If conjunction takes the minimum, the multiplicity we assign
to $\neg S(x,y)$ places an upper bound on how many copies
we \emph{keep}.
Consider now $S\setminus S$ and $R\setminus S$.
Removing $2$ copies leaves $0$ in the first case and $1$ in
the second.
To obtain $0$ in the first case, our upper bound would have
to be $0$.
But the same upper bound would then leave us with $0$ copies
in the second case as well.

\subsubsection{Union and disjunction.}
Over sets, the union $R\cup S$ contains precisely the tuples
satisfying
\[
    R(x,y)\lor S(x,y).
\]
\HA{Additive bag union}[bag union] keeps all $3+2=5$ occurrences of $(a,b)$.
Our disjunction succeeds once because at least one operand
succeeds.

Interpreting disjunction as addition is itself unproblematic.
Indeed, this is the familiar interpretation in the
\HA{natural-number semiring}~\cite{green2007provenance}.
Libkin~\cite[Theorem~4.1]{libkin2026declarative} shows that
the difficulty arises when we additionally require
$F\land\neg G$ to express bag difference and the familiar
Boolean rewrite
\begin{equation}
    F\land\neg G\equiv\neg(\neg F\lor G)
    \label{eq:exclusion-rewrite}
\end{equation}
to preserve multiplicities.

The intuition is that these axioms require negation to be
\emph{reversible}.
To see why, let $G$ have multiplicity $0$.
Removing zero copies on the left of \cref{eq:exclusion-rewrite}
and adding zero copies inside the parentheses on the right
leaves us with
$c(F)=c(\neg\neg F)$.
Negating twice must therefore recover the original multiplicity.

Yet bag difference can irreversibly discard information.
Removing either $2$ or $3$ copies from a bag containing $2$
copies gives the same empty bag.

To see the difficulty, fix $c(F)=2$ and write $k=c(\neg F)$.
As $c(G)$ changes from $2$ to $3$, the multiplicity of
$\neg F\lor G$ changes from $k+2$ to $k+3$, since disjunction
adds multiplicities.
Yet \cref{eq:exclusion-rewrite} requires the outer negation
to map both counts to $0$.
Negating $0$ once more would then have to recover both
$k+2$ and $k+3$.
No function of the count alone can do that.

Our algebra of nullary bags deliberately gives up reversibility.
Double negation recovers the \emph{support} of a count,
\[
    c(\neg\neg F)=h(c(F)).
\]
Consequently, \cref{eq:exclusion-rewrite} preserves Boolean
truth but need not preserve multiplicities.

\subsubsection{Which axioms we keep}
We retain Libkin's proposal to define multiplicities
recursively under a given assignment.
We also agree that a join should count matching pairs.
Where we differ is in what we require the logical
connectives to express.

\Cref{tab:bag-qualifier-counts} compares our algebra of
nullary bags with the three compatibility requirements
considered by Libkin~\cite[Section~4]{libkin2026declarative}
and the familiar
\HL{natural-number semiring} interpretation of positive
relational algebra~\cite{green2007provenance}.%
\footnote{The ARC column gives the counting rules of the
present paper. Our earlier account of
ARC~\cite[Sections~2.7 and~2.8]{gatterbauer2026abstract}
read a nested existential as an existence test and
identified union with disjunction. Here every bounded
existential enumerates. We can recover the existence
test by double negation. Disjunction tests whether
either qualifier succeeds, whereas additive bag union
adds the two multiplicities.}

\begin{table}[tbp]
\caption{What does each formula count?
For $F=R(x,y)$ and $G=S(x,y)$ under the assignment
$\eta=\{x\mapsto a,y\mapsto b\}$, we have $m=c(F)=3$
and $n=c(G)=2$.
Each number appears beside the rule that produces it.
A \textcolor{blue!75!black}{\ding{51}} indicates agreement
with Libkin's corresponding axiom for all multiplicities and a
\textcolor{red!80!black}{\ding{55}} indicates disagreement.
The dash indicates that the \HL{semiring operations}[natural-number semiring] alone
supply no negation.}
\label{tab:bag-qualifier-counts}
\centering
\small
\setlength{\tabcolsep}{3pt}
\renewcommand{\arraystretch}{1.3}
\newcommand{\groupgap}{\makebox[1em]{}}
\begin{tabular}{@{}l c lr c lrl c lrl@{}}
\toprule
\textbf{Formula}
    & \groupgap
    & \multicolumn{2}{c}{{Libkin's axioms}~\cite{libkin2026declarative}}
    & \groupgap
    & \multicolumn{3}{c}{{ARC}}
    & \groupgap
    & \multicolumn{3}{c@{}}{{$\mathbb N$-semiring}~\cite{green2007provenance}}\\
\cmidrule{1-1}
\cmidrule{3-4}
\cmidrule{6-8}
\cmidrule{10-12}
$F\land G$
    &&
    $\min(m,n)$ & $2$
    &&
    $m\cdot n$ & $6$ & \textcolor{red!80!black}{\ding{55}}
    &&
    $m\cdot n$ & $6$ & \textcolor{red!80!black}{\ding{55}}\\
$F\lor G$
    &&
    $m+n$ & $5$
    &&
    $h(m+n)$ & $1$ & \textcolor{red!80!black}{\ding{55}}
    &&
    $m+n$ & $5$ & \textcolor{blue!75!black}{\ding{51}}\\
$F\land\neg G$
    &&
    $\max(m-n,0)$ & $1$
    &&
    $m\cdot\bar h(n)$ & $0$ & \textcolor{red!80!black}{\ding{55}}
    &&
    \multicolumn{3}{c@{}}{---}\\
\bottomrule
\end{tabular}
\end{table}

Each row examines one of the three compatibility
requirements considered by
Libkin~\cite[Section~4, conditions~(1)--(3)]{libkin2026declarative}.
His impossibility results establish that these
requirements cannot all be satisfied simultaneously.

Our interpretation departs from each of them for
a different reason:
Our conjunction counts matching pairs even when both
conjuncts have the same free variables.
Disjunction tests whether either operand succeeds,
and negation tests for absence.
A language can still provide intersection, additive union,
and bag difference as separate \HL{collection operators}.

Interestingly, only in the third row can the two
interpretations disagree on \emph{truth}.
In the first two rows, the respective counts are positive
under exactly the same conditions.
In the third, bag difference tells us whether $(a,b)$
occurs \emph{more often} in $R$ than in $S$.
The formula $F\land\neg G$, however, requires that $(a,b)$
occur in $R$ and be \emph{absent} from $S$.
In our example, the former is true and the latter false.

We are willing to let logical connectives count differently
from their familiar counterparts in relational algebra.
What we insist on is that we can always recover the ordinary
truth of a formula from its multiplicity.
In \cref{sec:truth-and-multiplicity}, we introduced this
requirement of \emph{\HL{recovery of Boolean truth}} for
conjunction.
We now extend it to \emph{every formula}.
Whatever a formula counts, its multiplicity should be
positive exactly when the formula is true.

We next prove that our semantics meets this requirement
for the entire \HL{logical fragment} of ARC, under every
assignment and on every finite bag database.

\subsection{From multiplicities to truth}
\label{sec:counts-and-truth}

Suppose we switch from set to bag semantics but care only
about which tuples occur in the answer.
Can we keep the very same query (and even the very same
diagram) and simply change the \emph{\HL{semantic conventions}}?

Return to the unary bags of \cref{sec:truth-and-multiplicity}.
The tuple $(a)$ occurs $3$ times in $R$ and $2$ times in $S$.
There are two ways to determine whether $(a)$ occurs in
their natural join.
We can count the $6$ matching pairs and ask whether $6$
is positive.
Or we can first ask whether $(a)$ occurs in each input
and combine the two answers with Boolean conjunction.
\begin{equation}
    \begin{array}{ccc}
        (3,2) & \xrightarrow{\ \cdot\ } & 6\\
        {\scriptstyle h\times h}\downarrow && \downarrow{\scriptstyle h}\\
        (1,1) & \xrightarrow{\ \land\ } & 1
    \end{array}
    \label{eq:support-commutes-conjunction}
\end{equation}
Both paths lead to the same answer.
We say that the diagram \emph{\HA{commutes}}.
The two paths agree for \emph{any} pair of counts because
a product of natural numbers is positive exactly when
both factors are positive.
In algebraic terms, the \HL{support map}[support] $h$
preserves conjunction.

We will use the same idea for each connective and quantifier.
Once the two paths agree at every step, they agree for
the formula as a whole, however deeply its negations
and quantifiers are nested.

\subsubsection{Our focus: the logical fragment of ARC}
\label{sec:arc-logical-fragment}
We study the \emph{\HA{logical fragment of ARC}[logical fragment]}
consisting of two-valued comparisons of tuple attributes with
each other or with constants, the truth constants $\top$ and $\bot$,
the connectives in \cref{eq:bag-qualifier-connectives},
and enumeration over finite input bags.
We allow arbitrary nesting of these constructs.
A comparison contributes $1$ when true and $0$ when false.
Similarly, $c(\top)=1$ and $c(\bot)=0$.

Counting occurrences of a candidate tuple in an input bag
requires no separate rule.
Recall the qualifier $F=\exists r\in R[r.A=q.A]$ from
\cref{sec:formula-multiplicity}.
At $q=(a)$, we obtained $c(F)=3$ even though each comparison
contributes at most $1$.
The comparison tests each occurrence, and enumeration adds
their contributions.

\subsubsection{Existential quantifiers become enumeration}
For a fixed outer assignment, read the body of $\exists r\in R[F]$
once for each occurrence in $R$.
Write $\eta[r\mapsto t]$ for the assignment that gives $r$ the tuple $t$
and leaves every other variable unchanged.
The whole rule is a sum with one term \emph{per occurrence}, including
repeated occurrences of the same tuple.
\begin{equation}
    c_{\eta}\bigl(\exists r\in R[F]\bigr)
    =\sum_{t\in R} c_{\eta[r\mapsto t]}(F).
    \label{eq:bag-counting-binder}
\end{equation}
In our example the sum has $3$ terms even though we assign
$r$ the same value $(a)$ in all three.
The sum specifies a number without specifying a traversal order.

In our interpretation, enumeration counts how many matches there
are, whereas disjunction tests whether there is at least one.
To see why we want both operations, fix an occurrence of $r$
with $r.A=a$ and let
\begin{equation}
    E(r)=\exists s\in S[r.A=s.A].
    \label{eq:E(r)}
\end{equation}
Both occurrences in $S$ match.
Thus $E(r)$ evaluates to $B_2=\arcBag{(),()}$ and $c(E(r))=2$.
A disjunction of the two successful comparisons would give only
$B_1$, since $h(1+1)=1$.

Recall that double negation applies the support map $h$ to
the count of a formula.
Where we place the double negation therefore determines
when we discard duplicates.
\begin{equation}
\begin{aligned}
    c\bigl(\exists r\in R[E(r)]\bigr)
        &=2+2+2=6,\\
    c\bigl(\exists r\in R[\neg\neg E(r)]\bigr)
        &=h(2)+h(2)+h(2)=3,\\
    c\bigl(\neg\neg\exists r\in R[E(r)]\bigr)
        &=h(2+2+2)=1.
\end{aligned}
\label{eq:placement-of-double-negation}
\end{equation}
The first expression counts all matching pairs.
The second asks separately for each occurrence in $R$ whether it has a
match and counts the occurrences that do.
The third asks just once whether any matching pair exists.
All three give the same Boolean answer, $h(6)=h(3)=h(1)=1$.%
\footnote{Our earlier presentation of ARC gave a nested
existential this \HA{semijoin} interpretation and identified
union with disjunction~\cite[Sections~2.7 and~2.8]{gatterbauer2026abstract}.
Here we distinguish additive bag union from qualifier
disjunction and give $\exists$ a uniform interpretation.
It always enumerates.
Under set semantics, enumeration already amounts to an
existence test.
Under bag semantics, we can recover this test explicitly
by writing $\neg\neg E(r)$ or, in the extended language
of ARC, by grouping without grouping attributes,
$\Gamma()\,s\in S[r.A=s.A]$.
The latter formulation makes particularly clear why the
number of matches beyond the first is immaterial.
If there are no matches, no group forms, giving $B_0$ (false).
Otherwise, all matches form a single group that contributes
one empty tuple, giving $B_1$ (true).}

\subsubsection{The result for arbitrary formulas}
For each formula under each assignment we want a well-defined
count that also tells us whether the formula is true.
Write $h(D)$ for the database obtained by replacing each input bag $R$
by its set $h(R)$ of distinct tuples.
Write $F^{\mathbb B}$ for the ordinary Boolean reading of $F$.
It uses the usual logical connectives and reads $\exists r\in R[F]$
as asking whether some tuple in $R$ satisfies $F^{\mathbb B}$.

Closely related results are familiar from provenance
semantics.
Green et al.~\cite[Proposition~3.5]{green2007provenance}
show that semiring homomorphisms commute with
positive relational algebra queries.
Gr\"adel and Tannen~\cite[Proposition~5 of the
preprint]{gradel2025provenance} show that, under
model-defining interpretations over positive semirings,
a first-order sentence is true exactly when its
semiring value is nonzero.

Their treatment of first-order logic uses negation
normal form.
Here we interpret negation directly on the count of
an arbitrary subformula and distinguish the counting
rules for disjunction and enumeration.
The following theorem establishes truth recovery
for these choices.

\begin{theorem}[Recovering truth from bag semantics]
\label{thm:truth-from-counts}
Let $D$ be a finite bag database and $F$ a formula of the logical
fragment of ARC.
For every assignment $\eta$ defined on the free variables of $F$,
the rules for comparisons and truth constants, together with
the rules for connectives and enumeration in
\cref{eq:bag-qualifier-connectives,eq:bag-counting-binder},
determine a unique count $c_{D,\eta}(F)$.
Assignments that agree on those variables give the same count.
The count is positive exactly when $F^{\mathbb B}$ is true under $\eta$
in $h(D)$,
\begin{equation}
    c_{D,\eta}(F)>0
    \quad\Longleftrightarrow\quad
    (h(D),\eta)\models F^{\mathbb B}.
    \label{eq:bag-tarskian-support}
\end{equation}
\end{theorem}

\begin{proof}
We first show that the count is well defined and then establish
\cref{eq:bag-tarskian-support}.
Both arguments proceed by induction on the formula.

\emph{Counts.}
Comparisons and truth constants give a unique count using only the values
of their free variables.
Each connective determines its count from those of its operands.
For $\exists r\in R[F]$, consider two assignments that agree on the free
variables of the whole expression.
Once we assign the same $t$ to $r$ in both, they agree on every free
variable of $F$.
By induction the corresponding summands in \cref{eq:bag-counting-binder}
are equal.
The sum is a natural number since $R$ is finite, and is $0$ if $R$ is empty.

\emph{Truth.}
Assume the equivalence in \cref{eq:bag-tarskian-support} holds for each
immediate subformula under every assignment to its free variables.
\begin{enumerate}
    \item Comparisons and truth constants have count $1$ when true and
    $0$ when false.
    Removing duplicate tuples changes none of the values being compared.

    \item A product is positive exactly when both factors are positive.
    By induction, this means both conjuncts are true.

    \item Negation succeeds exactly when the operand has count $0$.
    By induction, this means the operand is false.
    The two derived connectives follow from their definitions in
    \cref{eq:bag-qualifier-connectives}.

    \item A sum of natural numbers is positive exactly when at least one
    term is positive.
    Repeating a term cannot change whether such a term exists.
    By induction under $\eta[r\mapsto t]$, the sum is positive exactly
    when some $t$ in $h(R)$ makes $F^{\mathbb B}$ true.
    This is the Boolean meaning of the bounded existential.\qedhere
\end{enumerate}
\end{proof}

\subsubsection{What follows for queries?}
Recall the commuting diagram in \cref{eq:support-commutes-conjunction}
illustrating how $h$ preserves conjunction.
We obtained the same truth value whether we applied $h$
before or after combining the two counts,
\[
    h(3\cdot 2)=h(3)\land h(2).
\]
We can now replace the two counts by an entire database
and conjunction by an entire query.

\begin{corollary}[Support commutes with query evaluation]
\label{cor:support-commutes}
Let $Q_{\mathbb N}$ and $Q_{\mathbb B}$ denote the bag
and set interpretations of the same query $Q$ in the
\HL{logical fragment} of ARC.
For each finite bag database $D$, suppose that the free
variables range over the same finite domains under both
interpretations.
For example, we may take the active domain of $D$
together with the constants occurring in $Q$ as the
domain of attribute values.
Then
\begin{equation}
    h\bigl(Q_{\mathbb N}(D)\bigr)
    = Q_{\mathbb B}\bigl(h(D)\bigr).
    \label{eq:query-support}
\end{equation}
\end{corollary}

In other words, the following diagram commutes.
\[
    \begin{array}{ccc}
        D & \xrightarrow{\ Q_{\mathbb N}\ } & Q_{\mathbb N}(D)\\
        {\scriptstyle h}\downarrow && \downarrow{\scriptstyle h}\\
        h(D) & \xrightarrow{\ Q_{\mathbb B}\ } &
            Q_{\mathbb B}\bigl(h(D)\bigr)
    \end{array}
\]
We can eliminate duplicates from the inputs and evaluate
the query under set semantics, or evaluate the query under
bag semantics and eliminate duplicates from the result.

\begin{proof}
Let $F$ be the body of $Q$.
For each candidate answer tuple $t$, let $A_t$ be the
finite set of assignments to the free variables of $F$
that produce $t$ in the head of $Q$.

Under bag semantics, each distinct assignment contributes
its count exactly once.
Thus
\[
    c_t(Q_{\mathbb N}(D))
    = \sum_{\eta\in A_t} c_{D,\eta}(F).
\]
When the output variable $q$ is the only free variable,
$A_t$ consists of the single assignment $q\mapsto t$.
All multiplicities of matching input tuples are already
accounted for by enumeration inside $F$.

The sum is positive exactly when at least one summand
is positive.
By \cref{thm:truth-from-counts}, this happens exactly
when some $\eta\in A_t$ satisfies $F^{\mathbb B}$
on $h(D)$, which is precisely the condition for
$t\in Q_{\mathbb B}(h(D))$.
\end{proof}

The same argument extends to grouping used solely to
eliminate duplicates.
Grouping by all attributes replaces each multiplicity $n$
by $h(n)$ and thus preserves its support, since $h(h(n))=h(n)$.

This brings us back to one of the original design goals of ARC.
How much of a query do we need to change when we switch
\HL{semantic conventions} from sets to bags?
For the \HL{logical fragment} of ARC, \cref{cor:support-commutes}
gives a particularly simple answer.
If we care only about \emph{which} tuples occur, we need
to change \emph{nothing}.
We can keep the very same expression and the very same
diagram, even with arbitrarily nested negations.%
\footnote{Preserving multiplicities is a different matter.
An existential $\exists r\in R[F]$ that tests for a match
under set semantics can count several matches under bag
semantics.
To retain the test, we can write $\neg\neg\exists r\in R[F]$
or use grouping without grouping attributes, written as
$\Gamma() r\in R[F]$ in the latest version of ARC.}

\subsubsection{Beyond the logical fragment of ARC}
For queries in the logical fragment of ARC, repeating an
input tuple can change \emph{how often} an answer occurs,
but never \emph{which} answers occur
(\cref{cor:support-commutes}).
How far does this property extend?
We leave a general characterization for future work.
The following three observations illustrate why the
presence or absence of aggregation alone cannot settle
the question.

1: The property fails for some aggregates.
We can specify an aggregate by saying which values the
satisfying assignments contribute and which function to
apply to that bag of values~\cite[Section~3]{hella2001aggregate}.
Consider \texttt{select count(*) from R}.
Removing duplicates before counting gives $(1)$.
Removing duplicates after counting gives $(3)$.
The multiplicity has become an attribute value.

2: The property can fail even without aggregation.
Recall \HL{bag difference}[difference].
With three copies of $(a)$ in $R$ and two in $S$,
$R\setminus S$ contains one copy of $(a)$.
Remove duplicates first and the two remaining copies cancel.

3: The property holds even for some aggregates.
Repeating a value cannot change the minimum of a collection.
Indeed, even $\min(A)+1$, which can produce a value absent
from the input, gives the same answer with or without
duplicates.

\subsection{Which counting rules should we choose?}
\label{sec:choice-of-counting-rules}

In \cref{eq:placement-of-double-negation}, we varied the
formula while keeping the counting rules fixed.
The three counts $6$, $3$, and $1$ all told us that
there was a match.

We now turn to the counting rules themselves.
Recall that in \cref{eq:bag-qualifier-connectives} we chose
rules for conjunction and negation and derived those for
disjunction and implication.
How much of this choice is forced by the requirement
that counts recover Boolean truth?

\subsubsection{Which rules recover Boolean truth?}
Consider any logical connective with $k$ operands.
For example, negation takes one operand and conjunction takes two.
Each operand can itself be an arbitrarily complex formula.
Suppose the multiplicity of the resulting formula depends
only on the multiplicities of its $k$ operands.
Write $f_{\mathbb N}$ for the corresponding counting rule
and $f_{\mathbb B}$ for the intended Boolean operation.
Recall the two ways of determining whether our join had a match.
We can generalize this observation to any connective by asking
whether the following diagram \emph{\HL{commutes}} for every
choice of input counts.
\begin{equation}
    \begin{array}{ccc}
        \mathbb N^k & \xrightarrow{\ f_{\mathbb N}\ } & \mathbb N\\
        {\scriptstyle h^k}\downarrow && \downarrow{\scriptstyle h}\\
        \{0,1\}^k & \xrightarrow{\ f_{\mathbb B}\ } & \{0,1\}
    \end{array}
    \label{eq:truth-paths}
\end{equation}
Along the upper path, we first combine the counts and then
ask whether the result is positive.
Along the lower path, we first ask whether each count is
positive and then combine the answers using the ordinary
Boolean connective.

For conjunction, for example, the diagram commutes exactly when
\[
    h\bigl(f_{\mathbb N}(m,n)\bigr)=h(m)\land h(n)
\]
for all natural numbers $m$ and $n$.
Here $\land$ on the right is ordinary Boolean conjunction.

With comparisons, truth constants, and enumeration fixed,
agreement of the two paths in \cref{eq:truth-paths} for every
connective and every input is \emph{necessary and sufficient
for recovering Boolean truth} over all finite bag databases.
To see necessity, choose arbitrary multiplicities
$n_1,\ldots,n_k$.
For each $i$, let $R_i(A)$ contain exactly $n_i$
copies of $(a)$ and define
\[
    F_i=\exists r_i\in R_i[r_i.A=q.A].
\]
Under the single assignment $q\mapsto(a)$, we have
$c(F_i)=n_i$ for every $i$.
Applying the connective to $F_1,\ldots,F_k$ therefore
turns any failure of \cref{eq:truth-paths} into a
counterexample to \cref{eq:bag-tarskian-support}.
It suffices because agreement of the two paths is exactly what the
induction needs at each connective.

Let $m=c(F)$ and $n=c(G)$.
Both $\min(m,n)$ and $mn$ are positive precisely when both inputs are
positive.
Both $m+n$ and $h(m+n)$ are positive precisely when either input is
positive.
Thus, if we choose conjunction and disjunction independently, \emph{all
four combinations} recover Boolean truth with our \HL{absence test}[absence] and
counting interpretation of $\exists$.

\subsubsection{Is enumeration just repeated disjunction?}
Libkin~\cite[Section~3]{libkin2026declarative} suggests reading
existential quantification as a disjunction over the possible
values of the quantified variable.
For $\exists r\in R[F]$, imagine writing down one disjunct
for each \emph{occurrence} in $R$, including repeats.
If disjunction adds the multiplicities of its operands,
\[
    c(F\lor G)=c(F)+c(G),
\]
then combining all these disjuncts gives precisely the sum
in \cref{eq:bag-counting-binder}.

This is a familiar choice.
In the 
\HL{natural-number semiring},
union adds multiplicities and
projection sums over the values projected
away~\cite[Definition~3.2]{green2007provenance}.
The corresponding rules for disjunction and existential
quantification also use addition in weighted and semiring
semantics~\cite{droste2009weighted,gradel2025provenance}.

In ARC, we deliberately make a different choice.
Enumeration adds counts, whereas disjunction tests whether
their sum is positive.
Recall the two successful comparisons in $E(r)$
from \cref{eq:E(r)}.
Enumeration gives $1+1=2$ and disjunction gives $h(1+1)=1$.
Disjunction tells us \emph{whether} there is a match.
Enumeration tells us \emph{how many}.

\subsubsection{Adding negation to the natural-number semiring}
Suppose conjunction multiplies and disjunction adds,
as in the $\mathbb N$-semiring
(\cref{tab:bag-qualifier-counts}).
To add negation, we need one more counting rule
that is consistent with our requirement of \HL{compositionality}.
Just as the count of a conjunction depends only on the
counts of its conjuncts, the count of a negation should
depend only on the count of its operand.
We therefore seek a function $N\colon\mathbb N\to\mathbb N$
such that
\[
    c(\neg F)=N(c(F)).
\]
Our absence test $N=\bar h$ makes the diagram in
\cref{eq:truth-paths} commute for negation, just as
multiplication and addition do for conjunction and
disjunction.

We cannot, however, derive such a negation from the
semiring operations alone.
Every expression built from addition, multiplication,
and natural-number constants is monotone in its input.
Recovering Boolean negation requires $N(0)>0$ and
$N(n)=0$ for every $n>0$.%
\footnote{Geerts and Poggi~\cite[Example~3]{geerts2010database}
extend the $\mathbb N$-semiring with \emph{monus} $\ominus$
(truncated subtraction) to express bag difference.
Interestingly, their extension also allows us to express
our absence test directly as $\bar h(n)=1\ominus n$.}

A further limitation emerges when we ask De Morgan's laws
to preserve \emph{multiplicities} as well as truth.
Suppose $F$ and $G$ are both false.
With our absence test, $\neg(F\land G)$ succeeds once,
whereas $\neg F\lor\neg G$ succeeds twice, once for
each disjunct.
It turns out that no choice of negation that recovers
Boolean truth can reconcile the two.

\begin{proposition}[Impossibility of De Morgan's laws over the $\mathbb N$-semiring]
\label{prop:de-morgan-semiring}
If conjunction multiplies and disjunction adds, the only
counting rule $N$ for negation satisfying both De Morgan
laws on counts is the constant zero function.
\end{proposition}

\begin{proof}
Let $m=c(F)$ and $n=c(G)$.
Translating the two De Morgan laws into counting rules gives
\[
\begin{aligned}
    \neg(F\lor G)&\equiv\neg F\land\neg G
    &\qquad N(m+n)&=N(m)\cdot N(n),\\
    \neg(F\land G)&\equiv\neg F\lor\neg G
    &\qquad N(m\cdot n)&=N(m)+N(n).
\end{aligned}
\]
Our absence test satisfies the first identity.
The second alone forces $N$ to vanish everywhere.
Indeed, setting $m=0$ gives
\[
    N(0)=N(0)+N(n),
\]
so $N(n)=0$ for every $n$.
Conversely, the constant zero function satisfies both identities.
\end{proof}

Such a negation would make even $\neg\bot$ false.

\subsubsection{What singles out our counting rules?}
We want a successful filter to preserve every occurrence
and an independent condition to move freely across enumeration.
As we saw in \cref{sec:qualifier-counts}, together these
requirements force conjunction to multiply counts.

In \cref{eq:bag-qualifier-connectives}, we derived disjunction
from conjunction and negation by defining
\(
    F\lor G\coloneqq\neg(\neg F\land\neg G).
\)
Interestingly, we arrive at precisely the same counting
rule by requiring disjunction to act as a \emph{test}.
Recovering Boolean truth tells us \emph{when} a disjunction
must succeed (whenever $m+n>0$), and the test requirement tells us
\emph{how often} (exactly once).
Together these requirements uniquely determine the truth of disjunction as
\[
    c(F\lor G)=h(m+n).
\]

In the following table, conjunction multiplies and negation tests
for absence in both columns.
Here $\equiv$ denotes equality of counts under every assignment.
\[
\begin{array}{lcc}
    \toprule
    & \text{Additive disjunction} & \text{ARC}\\
    \midrule
    c(F\lor G) & m+n & h(m+n)\\
    \text{Recovers Boolean truth} & \text{Yes} & \text{Yes}\\
    \neg(F\lor G)\equiv\neg F\land\neg G & \text{Yes} & \text{Yes}\\
    \neg(F\land G)\equiv\neg F\lor\neg G & \text{No} & \text{Yes}\\
    \neg\neg F\equiv F & \text{No} & \text{No}\\
    \bottomrule
\end{array}
\]
In ARC both De Morgan laws hold on counts, even though
double negation recovers only the support of a count.
For example, $\neg(\neg F\lor\neg G)$ has count $h(mn)$,
while $F\land G$ has count $mn$.

\subsection{Bag semantics can be answer-declarative. Does it matter?}
\label{sec:bag-declarativity-conclusion}

\subsubsection{How we arrived at this semantics}
Declarativity played little role in the design of ARC.
We developed ARC as an \emph{abstract reference language}
for comparing relational patterns across query
languages~\cite{gatterbauer2026abstract}.
We wanted to separate the relational pattern of a
query~\cite{10.1145/3639316,gatterbauerDunne2025patterns}
from how we present it (its \emph{\HL{modality}})
and how we interpret it (its \emph{\HL{semantic
conventions}})~\cite{gatterbauer2026vldbTutorial}.
In particular, we wanted to interpret the
\emph{same expression} over both sets and bags.
A natural starting point was to view a set as a bag
in which each tuple occurs at most once.

The tuple perspective allowed us to read
the same equality in two directions.
Recall the \HL{assignment predicate} $q.A=r.A$
in \cref{eq:2-path TRC}.
Given an input tuple $r$, it tells us what to
put in $q.A$.
Given a candidate answer $q$, it tells us what
to look for in column $A$ of $R$.
Once we fix all the free variables of a qualifier,
it has no further attribute values to supply.
We can record each success with a copy of the
empty tuple $()$.
A set of such tuples tells us \emph{whether}
the qualifier succeeds and a bag \emph{how often}.

What happens when we join two such
\HL{nullary bags}[nullary bag]?
With no attributes to compare, every occurrence
in one bag matches every occurrence in the other.
This is why conjunction multiplies counts in our
\HL{algebra of nullary bags}[nullarybagalgebra]
\cref{eq:bag-qualifier-connectives}.
Negation simply tests for absence.%
\footnote{In their work on SQL query equivalence,
Chu et al.~\cite[Section~3.1]{chu2018axiomatic}
arrived at the same two operations.
All four of our connectives are definable in their
natural-number U-semiring.
Our double negation coincides with their
\emph{squash} operator.}

\subsubsection{The risk of overlooking the assumptions behind impossibility results}
An impossibility result is often easier to remember
than the assumptions under which it was proved.
Libkin's proofs establish that certain familiar properties
of sets cannot all be preserved over bags.
His abstract concludes that ``\emph{Bag semantics
therefore exists only in the realm of procedural
languages}.''%
\footnote{In his concluding discussion,
Libkin~\cite[Section~7]{libkin2026declarative}
is more cautious:
``\emph{While not totally excluding the possibility that one day we will find a theoretical abstraction that provides a bag-based semantics for purely declarative languages, [...]}''}
Our reservation concerns the word \emph{therefore}.
We follow Libkin~\cite[Section~3]{libkin2026declarative}
in asking how often a given assignment satisfies
a formula and in defining the answer recursively.
Indeed, we have shown that our
\HL{algebra of nullary bags}[nullarybagalgebra]
in \cref{eq:bag-qualifier-connectives}
gives the \HL{logical fragment of ARC}[logical fragment]
a declarative semantics in precisely this sense.

Where we differ is in what we require the logical
connectives to express.
Why should a language that offers bag intersection
have to express it by conjunction?
We can interpret conjunction uniformly as a join
and offer intersection as a separate
\HL{collection operator}[collection operators].

\subsubsection{What changes for the optimizer?}

How much additional \HL{evaluation freedom} have
we gained by showing that bag semantics can be
\emph{answer-declarative}~(\circledAnswer)?
Actally none.
Libkin~\cite[Section~7]{libkin2026declarative} also considers it
``highly unlikely'' that showing that bag semantics
can be declarative would change how we specify the
semantics of query languages.
On this practical point we absolutely agree.
We have not gained any additional \HL{evaluation freedom} 
by showing that the bag semantics of ARC is
\emph{answer-declarative}~(\circledAnswer).
ARC was \emph{evaluation-declarative}~(\circledEvaluation) from the outset.
Its \HL{conceptual evaluation strategy}, much like the
one we teach to explain SQL~\cite[Section~5.2]{ramakrishnanGehrke2003},
determines the result while leaving the implementation
free to choose how to obtain it.

Return to the join of our unary bags $R(A)$ and $S(A)$
from \cref{sec:introduction}.
Must an implementation enumerate all $6$ matching
pairs to know that there are $6$?
It can simply count the occurrences of $(a)$ in each
input and multiply the two counts.
Either way, it must return $3\cdot 2=6$ copies of $(a)$.

Recall from \cref{sec:introduction} that calling a
language ``declarative'' often amounts to an endorsement.
In the case of evaluation declarativity, it is easy
to see why.
Recall Hutton's advice to his Haskell
students~\cite[31:51]{hutton2024list}.
The more of the optimization we can confidently leave
to the compiler, the more we can concentrate on
expressing our intent.
This separation of concerns is precisely what makes
evaluation declarativity so attractive.
Read in this spirit, Libkin's conclusion that bag
semantics cannot be declarative would seem to score
a point for ``Team Set Semantics'' in the ongoing
debate over relational language design.
As neutral observers, we would gladly award the point,
albeit for a different reason.
Set semantics admits familiar rewrites that fail
over bags.

Consider again our join.
Under set semantics, we can stop at the \emph{first}
match in $S$ for each tuple in $R$.
This \HL{semijoin} suffices because $R$ and $S$
have the same schema.
Under bag semantics, however, the \emph{second}
match matters.
Ignoring it would leave us with $3$ copies of $(a)$
instead of $6$.
In this example, set semantics thus gives the
optimizer additional \HL{evaluation freedom}.
Since \emph{\HL{evaluation declarativity}[evaluation-declarative]}
is a matter of degree, we would enter the point
under~\circledEvaluation.

Libkin's question about extending Tarski's definition
of satisfaction, however, concerns
\emph{\HL{answer declarativity}[answer-declarative]}%
~(\circledAnswer).
Had we accepted the broader conclusion of his abstract,
we might well have overlooked that the very bag
semantics we had developed for quite different reasons
already admits an answer-declarative interpretation.
The key was to distinguish logical connectives,
which combine qualifiers, from collection operators,
which combine bags.
Our \HL{algebra of nullary bags}[nullarybagalgebra]
extends Tarski's recursive definition of satisfaction
from truth values to counts.

Recall the question from \cref{sec:introduction}.
Can a formula tell us \emph{directly} that $(a)$
qualifies $6$ times?
Under the \emph{same} assignment $q\mapsto(a)$,
the membership test for $R$ succeeds $3$ times
and the one for $S$ succeeds $2$ times
(\cref{sec:formula-multiplicity}).
Their conjunction thus succeeds $3\cdot 2=6$ times.

Notice the two roles of multiplication.
Earlier, we suggested multiplying the two counts
as an alternative to enumerating all matching pairs.
Here, multiplication is part of our recursive
definition of satisfaction.
The implementation does not need to multiply.
It can still enumerate all matching pairs and
return one copy of $(a)$ for each.
It need never even compute the number $6$ explicitly.

By \cref{thm:truth-from-counts}, throughout the
\HL{logical fragment of ARC}[logical fragment],
for every subformula and every assignment,
the answer to \emph{how often} also tells us
\emph{whether}.

This observation leaves the optimizer with precisely
the same freedom it had before.
What we have gained is a finer understanding of
two properties that the term ``declarativity''
had led us to conflate.
We can now discuss the merits of each independently:
In our example, moving from sets to bags costs us
a rewrite~(\circledEvaluation).
It did not cost us \emph{answer declarativity}~(\circledAnswer).

\smallsection{Acknowledgements}
I am especially  grateful to Molham Aref for our conversations about
the subtleties of relational languages, which deepened my
understanding and sharpened the arguments in this paper.
I also thank Diandre Sabale, Daniel Deutch, and Yael Amsterdamer
for exciting ongoing discussions about aggregates, 
and the participants in the SIGMOD'26 and VLDB'26
tutorials for their lively engagement and thoughtful questions.

\bibliographystyle{ACM-Reference-Format}
\bibliography{language-formalisation}

\newpage
\appendix

\newpage

\end{document}